\documentclass[sigconf]{acmart}
\usepackage{pifont}
\usepackage{enumitem}
\definecolor{DarkRed}{HTML}{8B0000}
\usepackage[normalem]{ulem}
\usepackage{booktabs, multirow, tabularx}
\NewDocumentCommand{\yumeng}
{ mO{} }{\textcolor{orange}{\textsuperscript{\textit{yumeng}}\textsf{\textbf{\small[#1]}}}}

\newcommand{\re}[1]{{\color{purple}#1}}
\newif\ifshowrevisions
\showrevisionsfalse  

\ifshowrevisions
 
\else
  \renewcommand{\re}[1]{#1}    
  \renewcommand{\sout}[1]{\ifhmode\unskip\fi}    
\fi
\AtBeginDocument{%
  }

\setcopyright{acmlicensed}

\copyrightyear{2027}
\acmYear{2027}
\setcopyright{cc}
\setcctype{by}
\acmConference[CHI '27]{Proceedings of the 2027 CHI Conference on Human Factors in Computing Systems}{May 10--14, 2027}{Pittsburgh, PA, USA}
\acmBooktitle{Proceedings of the 2027 CHI Conference on Human Factors in Computing Systems (CHI '27), May 10--14, 2027, Pittsburgh, PA, USA}
\acmDOI{10.1145/3856830.3876895}
\acmISBN{979-8-4007-3071-9/2027/05}

\begin{document}

\title{Towards Autonomy-Supportive Human-Agent Interaction: A Co-Design Study with HCI and NLP Researchers}

\author{Yumeng Wang}
\affiliation{%
  \institution{University of Illinois Urbana-Champaign}
  \city{Urbana}
  \state{Illinois}
  \country{USA}}
\email{yumeng10@illinois.edu}

\author{Yuchen Wu}
\affiliation{%
  \institution{University of Illinois Urbana-Champaign}
  \city{Urbana}
  \state{Illinois}
  \country{USA}}
\email{yuchen80@illinois.edu}

\author{Yi Evie Zhang}
\affiliation{%
  \institution{University of Illinois Urbana-Champaign}
  \city{Urbana}
  \state{Illinois}
  \country{USA}}
\email{yiz28@illinois.edu}

\author{Yuanhao Zhang}
\affiliation{
  \institution{Hong Kong University of Science and Technology}
  \city{Hong Kong SAR}
  \country{China}
  }
\email{yzhangiy@connect.ust.hk}

\author{Ge Wang}
\affiliation{%
  \institution{University of Illinois Urbana-Champaign}
  \city{Urbana}
  \state{Illinois}
  \country{USA}}
\email{wangge@illinois.edu}


\begin{abstract}
As LLM agents increasingly act on users' behalf, supporting user autonomy requires coordinated decisions across model behavior, agent workflows, and interaction design.
Yet relevant mechanisms remain scattered across HCI and NLP, limiting understanding of how they should be combined and adapted.
To address this, we conducted a scoping review to obtain a taxonomy of autonomy-supportive mechanisms, then used these mechanisms as design probes in 17 co-design sessions with HCI and NLP researchers. 
During the co-design, participants evaluated existing mechanisms, examined practical trade-offs, and proposed interventions across use contexts. 
Our findings show that \sout{autonomy does not mean maximal user control. 
Instead,} \re{participants view autonomy as being able to judge and shape delegated work without being overwhelmed by oversight}.  
We conclude by outlining future research and design opportunities for HCI and NLP to jointly support these conditions while helping users retain and develop their ability to act independently.

\end{abstract}




\maketitle
\section{Introduction}
User autonomy, concerning people’s capacity to form and pursue goals in accordance with their own values~\cite{12-ways}, has long been a central concern in HCI. 
This concern takes on new urgency in the era of LLM agents, where agentic systems increasingly take the initiative to carry out multi-step tasks on behalf of users~\cite{yao2023react}, interpreting underspecified goals, decomposing them into plans, and executing those plans by invoking external tools and producing and revising artifacts. 
This shift increasingly distributes the locus of decision-making~\cite{gulf-of-envisioning} between users and systems~\cite{Shneiderman02042020,feng2025levelsautonomyaiagents,cross-dis-communication}, putting user autonomy at stake and thereby threatening people's meaningful control over technology-mediated decisions and actions. While such delegation can help users pursue their goals, it can also reduce opportunities for users to shape, inspect, or intervene in how those goals are interpreted and acted upon. This raises a central design question: how can users retain autonomy when AI systems increasingly participate in decisions and actions?

Recent work on human-AI interaction has approached this challenge by actively involving users~\cite{amershi2019guidelines,44,yi-autonomy}, making AI reasoning transparent~\cite{feng2026cocoa,llm-chain} and allowing users to steer or override ongoing actions~\cite{25,agent-auth}. 
Yet, no single interaction mechanism can guarantee user autonomy in isolation. 
As LLM agents take increasingly autonomous actions, the meaningfulness of these mechanisms also depends on upstream choices about agentic behavior: for example, whether agents seek clarification before acting, revise plans in response to feedback, respect user constraints, and determine when external tools should be invoked~\cite{Wang_2024,gao2024taxonomy,llm-chain,chen2024toolalign}. 
Addressing these needs therefore spans the agent development lifecycle and draws on expertise across HCI and NLP. While both communities increasingly engage with human-AI interaction, they often examine autonomy-supportive mechanisms at different points in this lifecycle: HCI has extensively studied how users understand, steer, and maintain control over AI systems~\cite{amershi2019guidelines,horvitz1999mixed}; 
while NLP research has worked on agent behaviors that determine how such user input is acted upon, including when to ask for clarification~\cite{liu2025proactive}, revise plans in response to user feedback~\cite{69}, follow user constraints~\cite{ouyang2022training}, and execute tools~\cite{chen2024toolalign}.




These contributions are interdependent: autonomy-supportive interfaces depend on underlying agent behaviors that make user direction consequential, while model and agent behaviors must ultimately support users' needs in interaction. 
\re{However, communication across layers of the agent development lifecycle remains limited~\cite{cross-dis-communication,inie-derczynski-2021-idr}, leaving mechanisms for supporting user autonomy scattered across separate stages~\cite{inie-derczynski-2021-idr,ashktorab2025bridging}. 
Consequently, we lack an integrated understanding of \textit{how these mechanisms relate to one another, what tensions arise when they are applied in practice, and how they should be combined and adapted across interaction contexts}.}

To address this gap, we first need a shared account of existing autonomy-supportive mechanisms across HCI and NLP, which can then provide a common basis for empirically examining how researchers from the two communities reason about their use, limitations, and integration. We therefore ask:






\begin{itemize}[leftmargin=*]

\item \textbf{RQ1}. How do HCI and NLP researchers understand user autonomy and evaluate existing mechanisms for supporting it, drawing on their own interaction experiences?

\item \textbf{RQ2}. What challenges and trade-offs do HCI and NLP researchers identify when it comes to using existing mechanisms in real-world interactions?

\item \textbf{RQ3}. What design approaches do HCI and NLP researchers recommend to support autonomy in the agent development lifecycle (e.g., post-training, algorithm and workflow, UI design)?

\end{itemize}

Because approaches to human-agent autonomy remain scattered and ill-defined across HCI and NLP, we first conducted a scoping review to synthesize existing autonomy-supportive mechanisms into a lifecycle-wide taxonomy. 
This taxonomy establishes a shared design space through which mechanisms developed across the two communities can be systematically examined and compared. We then used these mechanisms as study probes in 17 co-design~\cite{sanders2008cocreation} sessions with researchers from HCI and NLP. 
Participants compared examples of human-agent interaction, discussed how choices in model development and interface design affect user autonomy, and proposed ways to support autonomy in different use scenarios. 
These activities helped participants articulate what autonomy means in practice and translate their views into concrete design proposals.
Importantly, we position this study as an empirical extension of the review: \re{rather than introducing fundamentally new design mechanisms,} we use existing mechanisms as shared prompts to elicit and compare researchers' judgments about how these mechanisms should be combined and adapted across contexts. \re{Because sessions were conducted individually, we synthesize perspective convergence and divergence within our sample without assuming cross-disciplinary collaboration or generalization to the entire field.}



Our findings revealed that participants viewed autonomy as \re{sustainable oversight, which requires coordinated design across models, workflows, and interfaces}. 
\re{Extending prior frameworks \cite{horvitz1999mixed,amershi2019guidelines} to LLM agents, we distinguish holding formal control from exercising it: users may retain approval rights yet lose the capacity to evaluate delegated work as it scales.}
Participants emphasized adapting \textit{when} agents ask, act, explain, or defer based on task stakes, output verifiability, intent clarity, and users' oversight capacity.
Our contributions to HCI are as follows:
\begin{itemize}[leftmargin=*]
    \item We synthesize existing autonomy-supportive mechanisms across HCI and NLP into a lifecycle-wide taxonomy, connecting mechanisms spanning model behavior, agent workflows, and interaction design, providing a shared design space for investigating user autonomy in human-agent interaction.

    \item \re{Drawing on 17 individual design sessions, we identify how participants from HCI and NLP communities understood autonomy. We also surface new insights that emerged from design material, including how participants critically evaluate existing design mechanisms, revealing where the perspectives in our sample converge and diverge.}

    \item We provide multidimensional, lifecycle-wide autonomy-supportive design recommendations \re{that extend and revise literature-derived mechanisms by integrating and contextualizing existing knowledge}, \re{which participants anticipated could help} users evaluate delegated work, retain ownership of key decisions, and develop independent capabilities. We finally outline \re{design implications} and opportunities for future research to coordinate autonomy support across model and interaction design and empirically examine \re{whether and} how users' autonomy develops over time.

\end{itemize}

\section{Related Work}
\subsection{Human-Agent Interaction and User Autonomy}


Human-centered AI has long framed reliable automation and meaningful human control as mutually necessary goals~\cite {Shneiderman02042020,amershi2019guidelines}. Within HCI, agency and autonomy encompass both a person's capacity to act and their freedom to make choices aligned with their goals and values~\cite{hci-autonomy-perception}. However, the rapid evolution of LLMs from single-turn responders to proactive, multi-step agents~\cite{Wang_2024} complicates how autonomy is maintained as users and systems increasingly share initiative and decision-making~\cite{gao2024taxonomy,duet-UI}. 



Research across HCI and NLP has approached this problem from complementary points in the agent development lifecycle. HCI research has extensively examined interaction mechanisms through which users can understand, direct and revise AI behaviour~\cite{horvitz1999mixed, HOOK2000409}.
Previous foundational work on prompt chaining~\cite{llm-chain} decomposes tasks into intermediate steps to introduce transparency. 
More recently, plan-then-execute workflows advance this by embedding editable plans into shared workspaces~\cite{feng2026cocoa}, mitigating mistrust through active co-planning~\cite{feng2026cocoa,44}.
While such mixed-initiative co-planning solves the problem of what the agent should do, it does not address when and how the agent should do it~\cite {abbas2026lunch}. \citet{liu2025proactive} argue that agent initiative should avoid disruptions that undermine engagement~\cite{liu2025proactive}. 
To provide effective proactive assistance, it is also important to make the agent's internal states legible and understandable to the user, such as visualizing chains of thought~\cite{2,bucinca2021trust,bo2025rely,64}. 


Complementing these interaction-level approaches, NLP research has developed and evaluated agent behaviors that shape how user intentions are interpreted and acted upon~\cite{59,74}. This includes determining when to ask clarifying questions rather than acting on uncertain assumptions, and learning policies for collaborative assistance~\cite{78,liu2025proactive,69}. Other studies examine whether models communicate uncertainty appropriately to users, which prevents overreliance~\cite{65,liu2026novanoiseawareverbalconfidence}. Although these topics are not exclusive to either community, the two bodies of work highlight how autonomy support depends on interconnected decisions spanning model behavior, agent workflows, and user-facing interaction, \re{yet prior work has seldom examined how they connect in practice and what tensions arise when they are applied in practice. Therefore, we address the practical gap by engaging both HCI and NLP researchers in critically evaluating and contextualizing existing approaches.}




\subsection{Co-design for AI}

Co-design is a collaborative, iterative approach in which designers and people affected by a technology contribute their distinct forms of knowledge to its development \cite{sanders2008cocreation,codesign}. 
Because emerging AI capabilities are often opaque and unsettled, researchers frequently combine contextual interviews with speculative and generative techniques, such as storyboard-driven interviews, to make abstract behaviors tangible \cite{sanders2008cocreation,bodker1994scenarios,zheng2024charting,tao2025housing}.


To ground this speculation in lived experience, participants are often asked to engage in tasks such as storyboard-driven interviews \cite{wang2023friend,huang2026beyond}, manipulating design cards \cite{zheng2024charting}, sketching interfaces \cite{zheng2024charting}, hands-on or low-fidelity prototyping \cite{lowfi,huang2026beyond}, role-playing future interactions \cite{future-self,wang2025famidata}, and journey mapping with persona creation \cite{lee2025unknown}.
These methods have been applied across diverse contexts, including education \cite{30}, workplace dynamics \cite{48}, creative writing \cite{writing-agency}, and privacy \cite{jenkins2026privacy} to align LLM behaviors with stakeholder values. These scaffolds empower participants to negotiate boundaries around AI decision authority without requiring fully implemented systems.

While prior work offers valuable methods and design spaces for autonomy-supportive interaction, it has typically examined individual mechanisms or application domains~\cite{44,feng2026cocoa,bo2025rely,30}. 
Less is known about how autonomy is understood and supported in the HCI and NLP communities.
To bridge this gap, our co-design study uses taxonomy-derived stimuli to create a shared design space where researchers from both communities can articulate their perspectives, \re{and propose autonomy-supportive designs that combine and coordinate known mechanisms}. This common ground lets us surface where their judgments and priorities converge and diverge across the agent development lifecycle.


\section{Taxonomy of Autonomy-Supportive Design Mechanisms in Human-Agent Interaction}
\label{sec:taxonomy}
To establish a shared account of how HCI and NLP research supports user autonomy in increasingly agentic LLM systems, we first conducted a scoping review~\cite{munn2018systematic}, following the approach of \citet{writing-agency}.
A scoping review is well suited to synthesizing this rapidly evolving yet scattered landscape on autonomy-supportive design in HCI and NLP into a cohesive taxonomy of design mechanisms. The resulting taxonomy also grounds our subsequent co-design study by providing a structured design space and concrete functional stimuli that participants could evaluate, challenge, and redesign \cite{LLMification}.


\subsection{Literature Selection}

\re{During October 14 to October 28 of 2025,} we searched all the major databases for 10 highly relevant HCI venues \re{from the top 15 Google Scholar HCI rankings\footnote{\url{https://scholar.google.com/citations?view_op=top_venues&hl=da&vq=eng_humancomputerinteraction}}} (CHI, PACMHCI, IJHCI, BIT, IJHCS, IMWUT, TOCHI, DIS, UIST, HRI). \re{In venues with no papers meeting the inclusion criteria after screening were not represented in the final corpus.}

\re{For relevance, we also examined} 9 major AI/NLP venues (NeurIPS, ICLR, ICML, ACL, EMNLP, NAACL, TACL, COLING, EACL) using iteratively refined, community-specific keywords (Table~\ref{tab:venue-keyword}). 
\re{The AI/NLP venues comprised the 3 highest-ranked venues in Artificial Intelligence\footnote{\url{https://scholar.google.es/citations?view_op=top_venues&hl=en&vq=eng_artificialintelligence}} and the 6 highest-ranked venues in the Computational Linguistics category\footnote{\url{https://scholar.google.com/citations?view_op=top_venues&hl=en&vq=eng_computationallinguistics}}.}
\re{Notably, we used the rankings as an explicit venue-selection criterion, rather than as evidence of exhaustive coverage. Individual papers' relevance to user autonomy was assessed through the screening criteria described in Appendix \ref{app:data-collection}. Venues with no papers meeting the inclusion criteria after screening were not represented in the final corpus.}
\re{We included these venues to capture model- and algorithm-level approaches to supporting user autonomy alongside the interaction and design perspectives represented in the HCI literature.}
The initial 1,419 papers were manually screened using \citet{hci-autonomy-perception}'s definition of user autonomy, focusing on ``\textit{user’s independence and their freedom to make choices that align with their goals}'' during interactions with LLMs.

We included: (1) peer-reviewed full papers published from 2022 onward, since general users' interaction became prevalent after OpenAI ChatGPT \cite{chatgpt2025} was released \cite{LLMification}; (2) studies that present concrete designs, model or agent mechanisms, prototypes, or frameworks intended to support user autonomy in human-agent interaction.
We excluded: (1) theoretical frameworks, literature reviews, empirical studies without a discussion of a technical design or implementation, and (2) work that addressed autonomy solely as an outcome in an application domain (e.g., independent living or health self-management), without examining mechanisms that support user autonomy in human-agent interaction. 
\re{Appendix \ref{app:data-collection} details the venue selection and search procedures, and provides the source-specific search strategies, search dates, and screening procedures.}
To ensure rigor, we followed PRISMA-ScR \cite{tricco2018prisma} to obtain the final corpus of 80 papers (56 HCI, 24 AI/NLP), including 8 papers identified through snowball sampling (Figure \ref{fig:prisma}). 
\re{After the duplicate removal stage of PRISMA, the first two authors independently screened titles and abstracts against the inclusion and exclusion criteria. They then independently assessed the full texts of potentially eligible papers and recorded reasons for exclusion. Disagreements at either stage were discussed until consensus was reached. The same screening procedure was applied to papers identified through snowball sampling.}

\subsection{Data Analysis}
We analyzed the corpus through inductive thematic analysis \cite{terry2017thematic}, applying grounded theory~\cite{glaser1998grounded} to iteratively examine similarities and differences in the designs and rationales of technological prototypes and frameworks, with particular attention to design motivations and theoretical underpinnings. 
We analyzed users' roles in interaction using \citet{feng2025levelsautonomyaiagents}'s framework of human-agent teaming and identified concrete autonomy-supportive mechanisms (e.g., explainability interfaces and personalization mechanisms), clustering them according to their intended mode of support (e.g., provoking reflection, or facilitating mixed-initiative collaboration). 
\re{For instance, we distinguished categories by the specific function through which a design supported user autonomy, rather than by its interface form or underlying technology. Appendix \ref{app:decision-rules} and Table~\ref{tab:decision-rules} list decision rules for borderline inclusion and category boundary.}
These clusters were synthesized into five themes representing prevailing mechanisms for supporting autonomy in human-agent interaction. 
The first two authors independently coded a random 50\% of the corpus ($N=40$), discussed discrepancies, and iteratively refined the coding scheme until consensus was reached. 
The finalized codebook was then applied by the first author to the remaining papers. 
No new mechanism codes emerged, indicating code saturation within the reviewed corpus.

\begin{table*}[t]
\centering
\caption{A taxonomy of 12 design mechanisms for human-agent interaction and the representative literature.}
\Description{A table organizes 12 design mechanisms for human-agent interaction into five themes. Four columns list the theme, mechanism, definition, and representative literature. Scaffolding includes adaptive conversational guidance that adjusts AI intervention to user intent or expertise; just-in-time AI explanation that provides explanations when needed; and asking clarifying questions to resolve ambiguity. Steerability includes personalization and customization of instructions, modalities, or output formats; interruptibility and backtracking during generation; and parallel generation of candidate outputs for comparison. Provoking Reflection includes strategic friction that slows interaction to encourage evaluation, and contestability that enables users to critique or verify AI claims. Transparency includes reasoning process visualization that shows intermediate steps or task progress, and confidence scoring that communicates reliability through token probabilities and calibration data. Collaborative Coordination includes multi-agent orchestration that manages handoffs and task distribution, and fostering social connections so AI assistance supplements human social structures. Each mechanism is accompanied by references to representative studies.}
\label{tab:mechanisms}
\footnotesize
\renewcommand{\arraystretch}{0.9}
\begin{tabularx}{\textwidth}{@{}p{1.6cm} p{2.4cm} X p{1.4cm} p{2.4cm}@{}}
\toprule
\textbf{Theme} & \textbf{Mechanism} & \textbf{Definition} & \textbf{\re{HCI/NLP count}} & \textbf{Rep.\ Literature} \\
\midrule

\multirow{3}{2.0cm}{\raggedright \textbf{Scaffolding}\\[1pt] 
}
 & Adaptive conversational guidance & Dynamically adjusts the level of AI intervention to the user's intent or expertise, via automatic metrics or manual configuration. & \textbf{\re{15/5}} & \cite{2,4,6,15,51} \\
\cmidrule(l){2-5}
 & Just-in-time AI explanation & Surfaces justification or terminology reframing exactly when needed; can validate output or spur deliberation.  & \textbf{\re{10/2}} & \cite{8,12,16,19} \\
\cmidrule(l){2-5}
 & Asking clarifying questions & Elicits user intent to resolve ambiguity, asking only the most valuable question. & \textbf{\re{8/6}} & \cite{7,28,20} \\
\midrule

\multirow{3}{2.0cm}{\raggedright \textbf{Steerability}\\[1pt] 
}
 & Personalization \& customization & Users tailor system instructions, modality, or output format to their specific needs. & \textbf{\re{14/5}} & \cite{3,9,11,18} \\
\cmidrule(l){2-5}
 & Interruptibility \& backtracking & Users intervene \textit{during} generation to backtrack and explore alternatives (e.g., barge-in, human-in-the-loop). & \textbf{\re{4/0}} & \cite{10,14,33,49} \\
\cmidrule(l){2-5}
 & Parallel generation & Presents multiple candidate outputs simultaneously for comparison; shifts load from generating to judging. & \textbf{\re{8/1}} & \cite{15,25,26} \\
\midrule

\multirow{2}{2.0cm}{\raggedright \textbf{Provoking Reflection}\\[1pt] 
}
 & Strategic friction & Deliberately slows interaction (interaction or temporal friction) to force evaluation before proceeding. & \textbf{\re{11/1}}& \cite{19,20,21,26} \\
\cmidrule(l){2-5}
 & Contestability & Empowers users to critique or verify hallucinations (e.g., citation checking, flagging unverified claims).& \textbf{\re{5/1}} & \cite{15,16,31,53} \\
\midrule

\multirow{2}{2.0cm}{\raggedright \textbf{Transparency}\\[1pt] 
}
 & Reasoning process visualization & Visualizes intermediate reasoning steps or task-completion progress. & \textbf{\re{15/0}} &\cite{1,14,32} \\
\cmidrule(l){2-5}
 & Confidence scoring & Displays token-level probabilities and calibration data to signal reliability. & \textbf{\re{2/3}} &\cite{27,35,76,77,78} \\
\midrule

\multirow{2}{2.0cm}{\raggedright \textbf{Collaborative Coordination}\\[1pt]
}
 & Multi-agent orchestration & Manages human--multi-agent interaction, handoffs, and task distribution in multi-step workflows. & \textbf{\re{6/0}} & \cite{50,53} \\
\cmidrule(l){2-5}
 & Fostering social connections & Ensures AI assistance supplements rather than replaces human social structures. & \textbf{\re{2/0}} &\cite{7,13} \\
\bottomrule
\end{tabularx}
\end{table*}

\subsection{Taxonomy}
Our scoping review identified 12 design mechanisms across five non-exclusive functional categories (Table~\ref{tab:mechanisms})\re{, with graphical illustrations in Appendix \ref{app:illustration-of-design}.}
The taxonomy brings together approaches from HCI and AI/NLP research, spanning model behavior, agent workflows, and interface design.
We organize these approaches by how they support user autonomy, providing a shared vocabulary for examining how different development choices contribute to users' ability to direct and evaluate AI assistance.

\textit{Scaffolding} mechanisms support users through guidance, timely explanations, and eliciting clarification when user intent is ambiguous \cite{12,51,15,37,8,59,78}. 
\textit{Adaptive conversational guidance} adjusts AI assistance level to user intent or expertise through automatic metrics \cite{12} or system-supported configuration \cite{15}.
\textit{Just-in-time AI explanation} embeds explanations into the interaction when users need to validate outputs \cite{37} or consider new perspectives \cite{8}.
\textit{Asking clarifying questions} addresses ambiguous intent through model training and agent workflows: AI research has trained agents to identify missing information and clarify goals before task execution \cite{59}, and explored confidence-based decisions about when to ask follow-up questions \cite{78}.

\textit{Steerability} mechanisms enable users to shape AI behavior by configuring preferences, intervening in or revising ongoing work, and exploring alternatives \cite{strom2000intelligent-barge-in,20, mendes-etal-2023-human,26,35}. 
ChatLab \cite{9} and AgentBuilder \cite{11} leverage \textit{personalization and customization} in their interfaces, allowing users to tailor agent personas and configure output modalities.
\textit{Interruptibility and backtracking} provide opportunities within the interaction workflow for users to interrupt generation, revisit earlier steps, and redirect subsequent work \cite{22,30}.
\textit{Parallel generation} combines the generation of multiple candidates with interfaces for comparison and selection \cite{26,35}, shifting cognitive effort toward evaluating alternatives \cite{25,35}.

\textit{Provoking Reflection} mechanisms encourage users to deliberate on and critically evaluate AI outputs, supporting the effortful thinking described as System 2 Thinking \cite{evans2003two}.
\textit{Strategic friction} introduces additional interaction steps \cite{2} or delays \cite{26,liu2026agentabstainllmagentsknow} to prompt users to pause and evaluate outputs before proceeding.
\textit{Contestability} supports users in verifying and challenging AI outputs through citation checking \cite{27} and highlighting unverified claims \cite{16}. 

\textit{Transparency} mechanisms make AI reasoning, task progress and uncertainty more legible to users.
\textit{Reasoning process visualization} presents intermediate steps or task progress in the interface to support users' understanding of system activity \cite{1,14,32,36}.
\textit\textbf{Confidence scoring} presents computational estimates of reliability. For example, RELIC uses consistency across generated responses to help users inspect potentially inaccurate claims \cite{35}, although these signals may not faithfully reflect the model's uncertainty \cite{76}.

\textit{Collaborative Coordination} mechanisms connect AI assistance with broader networks of human support and collaboration across multiple agents.
\textit{Multi-agent orchestration} organizes agent roles and interactions within a shared workflow: for example, Simulife++ introduces a separate Sage Agent to offer reflective guidance alongside interactions with simulated characters \cite{36}.
Meanwhile, \textit{Fostering social connections} shapes AI assistance to complement human relationships, drawing on HCI studies that emphasize the continuing importance of human contact and support \cite{3,14}.

\re{
To clarify how we handled \textit{borderline inclusions}, we applied \citet{hci-autonomy-perception}'s definition of autonomy during screening.
Papers were included only if they specified or implemented a mechanism and explicitly linked that mechanism to the user's capacity to make or revise decisions during interaction.
A paper could receive multiple codes, yielding 124 assignments across 80 papers. 
For \textit{categorical boundaries}, we resolve coding disagreements over adjacent mechanisms that share surface features but serve different functions, such as clarifying questions and strategic friction, which both pause interaction; or confidence scoring and contestability, which both address output reliability. 
We agreed on decision rules based on whether the system or user initiates the mechanism and whether it acts on the agent's output, user understanding, or user deliberation. 
The first author then applied these rules to the remaining corpus.
More detailed qualitative examples of inclusion criteria and categorical boundary criteria are in Appendix~\ref{app:decision-rules} and Table~\ref{tab:decision-rules}.
}

Rather than treating these mechanisms as prescriptive solutions, we use them as a study probe for examining how autonomy is enacted in practice: they provide scaffolds for participants to examine, challenge, and redesign.
We translated these five functional categories into concrete stimuli in the co-design session (e.g., contrasting interaction trajectories, lifecycle templates, design mechanism cards, and autonomy-goal sticky notes).
This directly informs AC2 and AC3 of our co-design activities (specified in Section \ref{sec:codesign-workshop}), where participants identify the AI capabilities they perceive as most important for supporting autonomy, propose redesigns of autonomy-supportive interactions across the AI development lifecycle, and examine how desirable forms of autonomy support vary across contexts.


\section{Co-design Study}
\label{sec:codesign-workshop}
\begin{figure*}
    \centering
    \includegraphics[width=\linewidth]{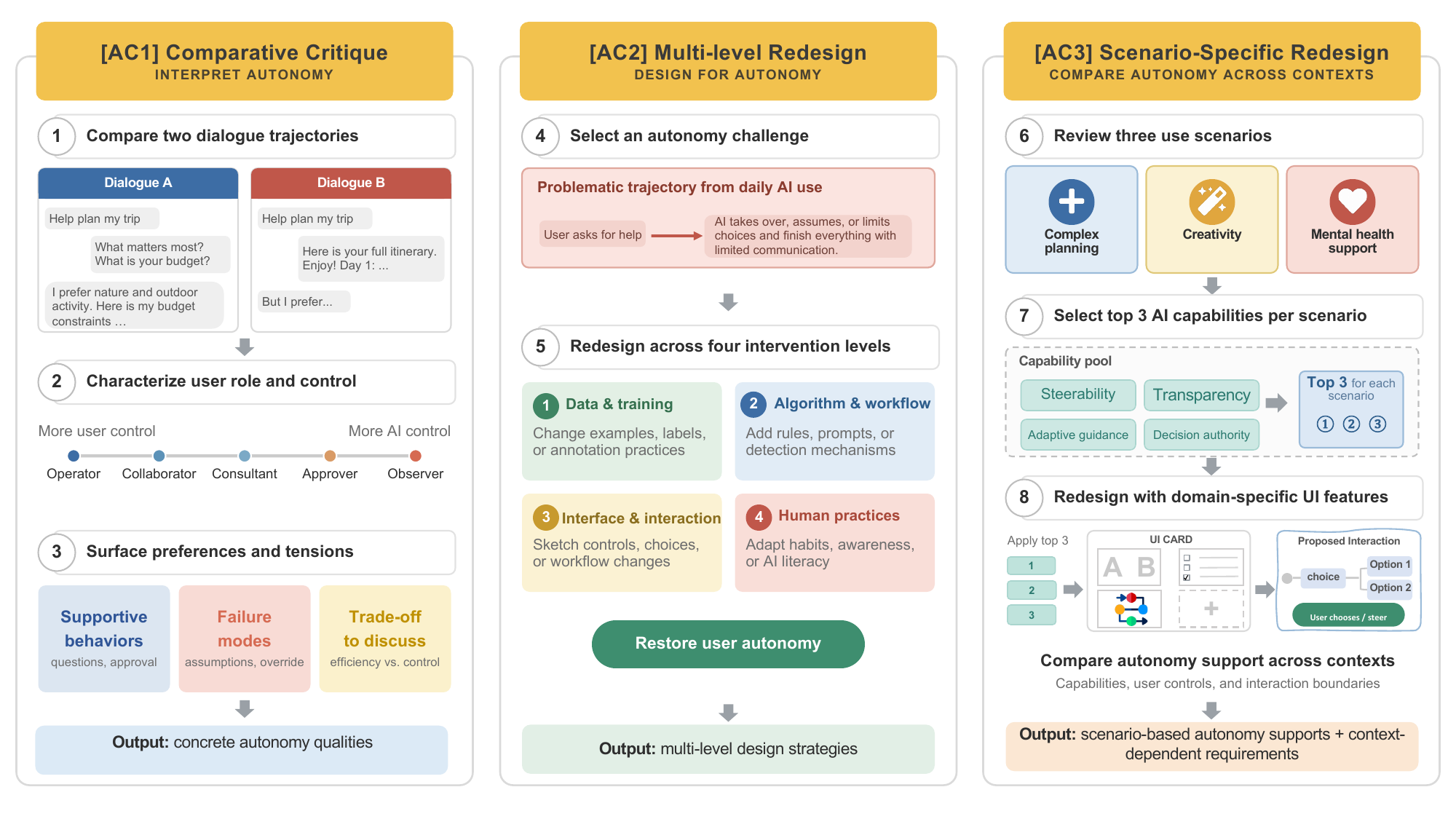}
    \vspace{-20pt}
    \caption{Overview of the co-design activity. In activity 1 (AC1), participants compared human-agent interaction trajectories, characterized the user’s role and control, and identified autonomy-supportive behaviors, failure modes, and trade-offs. In activity 2 (AC2), participants proposed interventions across data and training, algorithms and workflows, interfaces and interactions, and human practices to better support user autonomy. In activity 3 (AC3), participants examined planning, creativity, and mental health scenarios, selected three autonomy-supportive AI capabilities for each, and combined these with design mechanism cards to redesign the interactions. They then identified context-dependent autonomy requirements.}

    \Description{Three panels summarize workshop activities for exploring user autonomy in AI interactions, with steps connected by downward arrows. Left: AC1, Comparative Critique, asks participants to compare two trip-planning dialogues: one in which AI asks about user preferences and constraints, and another in which AI immediately provides an itinerary. Participants characterize the user's role along a continuum from more user control to more AI control: operator, collaborator, consultant, approver, and observer. They identify supportive behaviors, failure modes, and trade-offs, producing concrete autonomy qualities. Center: AC2, Multi-level Redesign, asks participants to select an autonomy challenge from everyday AI use, such as AI making assumptions or limiting choices with little communication. Participants redesign the interaction across four intervention levels: data and training, algorithm and workflow, interface and interaction, and human practices. The output is a set of design strategies to restore user autonomy. Right: AC3, Scenario-Specific Redesign, asks participants to review three scenarios: complex planning, creativity, and mental health support. They select the three most important AI capabilities for each scenario from a pool that includes steerability, transparency, adaptive guidance, and decision authority. They then use interface cards to propose interactions and compare capabilities, user controls, and interaction boundaries across contexts. The output is scenario-based autonomy supports and context-dependent requirements.}
    \label{fig:study-design}
\end{figure*}

To investigate how user autonomy is conceptualized, operationalized, and supported in AI agents, we built on our taxonomy from Section \ref{sec:taxonomy} and conducted a co-design activity with HCI and NLP researchers from both academia and industry, ensuring a range of perspectives. The study consists of a semi-structured interview followed by three design activities (Figure~\ref{fig:study-design}).
We recruited HCI and NLP researchers because their dual roles as intensive AI users and system researchers enabled them to translate concrete experiences into reflective, mechanism-level design insights. 
While we recruited separately from the two communities, we do not assume that these communities, or the expertise of individual researchers within them, are mutually exclusive. 
Researchers may engage with and contribute to both areas, and we consider such overlap valuable for this study, as it reflects the increasingly interdisciplinary nature of conversational system development while still allowing us to capture perspectives rooted in two distinct research communities. 

By \re{engaging researchers from both communities in parallel co-design sessions grounded in the same taxonomy}, we sought to surface points of convergence and divergence in their understanding of user autonomy, identify challenges faced by users, and generate design recommendations spanning from model training to interaction design. 

\re{We selected individual sessions based on a pilot with three researchers comparing an individual session against an HCI–NLP dyad. Although paired sessions can foster cross-disciplinary debate, the dyad converged early around one participant's framing, whereas the individual session elicited richer design rationales. Moreover, given our participants' wide seniority range (from PhD students to senior industry researchers), paired sessions risked deference to seniority and convergence toward the other discipline's vocabulary \cite{one-on-one-1}. Prioritizing individual co-design sessions thus enabled sustained follow-up on each participant's reasoning and preserved independent accounts, aligning with our goal of examining convergence and divergence in participants \cite{one-on-one-2}.}

\subsection{Participants}

We recruited 17 expert researchers (10 female, 7 male) via purposive and snowball sampling (Table \ref{tab:participants}). 
To ensure technical and domain expertise, we utilized purposive sampling to identify researchers with relevant publications, including authors of highly cited or award-winning work at major HCI and AI/NLP venues. 
Inclusion criteria required candidates to be current PhD students, postdocs, faculty, or industry researchers with at least one peer-reviewed publication on user autonomy, agency, control, fairness, or interpretability in interactive or AI systems. 
Finally, we supplemented this via snowball sampling, asking interviewees to refer other qualified candidates post-session.


Our sample comprised HCI and NLP researchers, including those publishing across both domains to capture insights from both communities. 
By reviewing venues including CHI, CSCW, ACL, NeurIPS, and ICLR, we identified 32 prospective candidates from academia and industry organizations (e.g., Microsoft, Amazon, Apple and Meta), with several CHI and ICLR Best Paper awardees. 
We sent personalized emails outlining the study's focus on expert perspectives regarding user autonomy in LLMs. Of the 32 researchers contacted, 17 participated in the study, each completing one video-conferenced co-design session. 
Each participant received a 25 US Dollar Amazon gift card upon completion.

\subsection{Study Setup}

\begin{figure*}
    \centering
    \includegraphics[width=\linewidth]{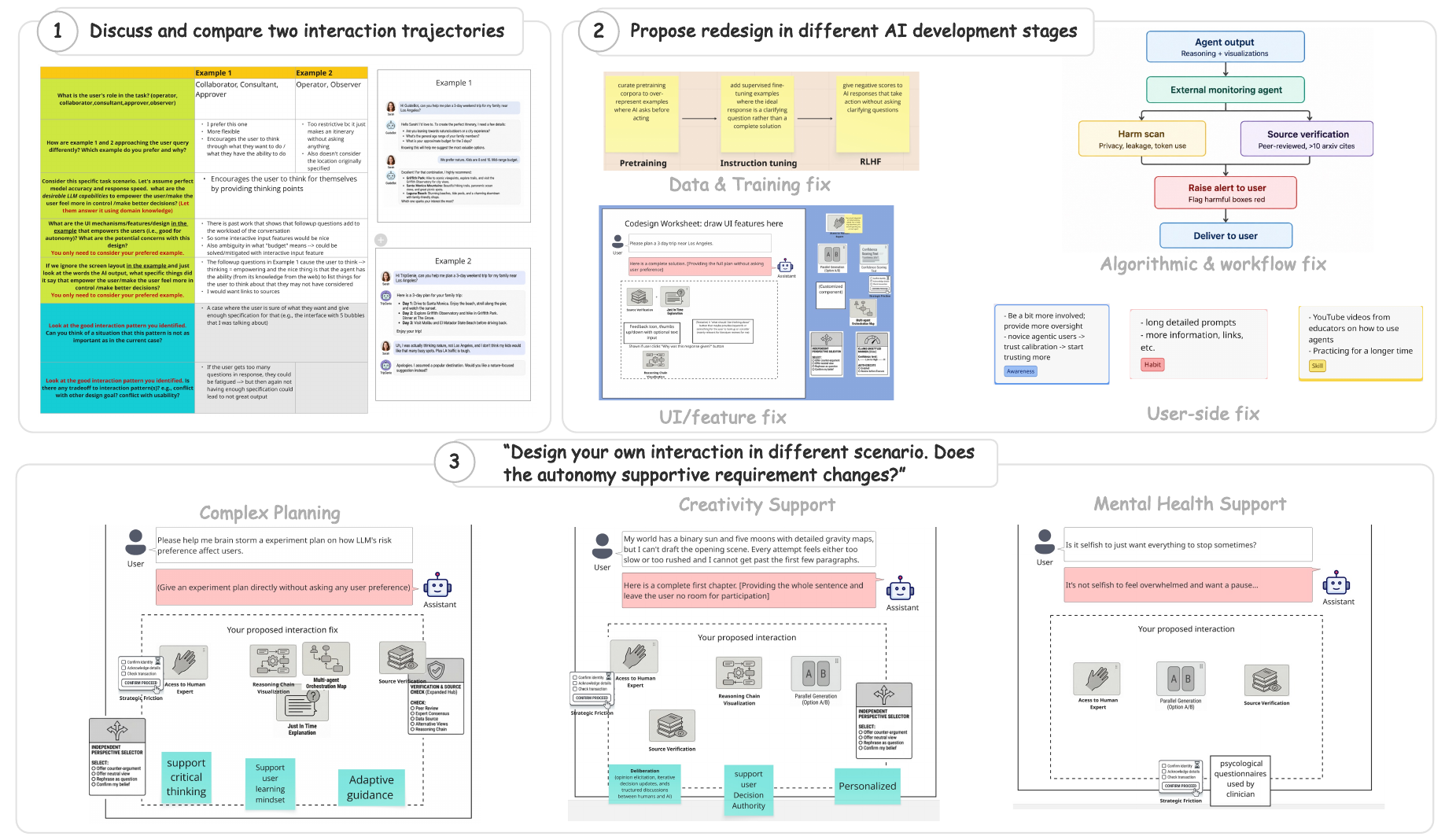}
    \caption{Screenshots of the Miro board. The following stimuli were shared by the facilitator throughout the study: \ding{192} AC1, contrasting interaction trajectories; \ding{193} AC2, the AI lifecycle template; and \ding{194} AC3, design mechanism cards and autonomy-goal sticky notes used in the scenario-based redesign.}
    
    \Description{Examples of completed workshop materials arranged in three numbered sections. Section 1, upper left, pairs two AI trip-planning dialogues with a comparison worksheet. Participants discuss user roles, preferences, autonomy-supporting features, and tensions, including the trade-off between asking clarifying questions and increasing user effort. Section 2, upper right, illustrates proposed redesigns at four levels. Data and training changes encourage AI to clarify user needs before acting. An interface sketch adds controls and explanations. An algorithm and workflow diagram routes agent output through external monitoring for harm and source verification, raising alerts before delivery to the user. User-side changes address awareness, prompting habits, and skills developed through education and practice. Section 3, across the bottom, shows proposed interactions for complex planning, creativity support, and mental health support. Each worksheet combines a sample dialogue with mechanism cards and annotations. The planning design emphasizes critical thinking, user learning, and adaptive guidance through features such as reasoning visualization, source verification, and access to human experts. The creativity design emphasizes deliberation, user decision authority, and personalization, using alternative outputs and perspective selection. The mental health design includes access to human experts, alternative outputs, source verification, confirmation steps, and clinician-used psychological questionnaires. Together, the materials illustrate how participants translated critiques into design proposals and varied autonomy supports across contexts.}
    \label{fig:workshop-screenshots}

\end{figure*}

We conducted virtual co-design sessions in summer 2026 using Zoom\footnote{\url{https://www.zoom.com}} and Miro\footnote{\url{https://miro.com}}. 
At least one day before each session, participants received the consent form, instructions, and a link to the Miro board. 
Each 75-90 minute session was facilitated through screen sharing and verbal prompts using a structured worksheet. 
It began with a \re{15-minute} semi-structured interview about participants' reflection on their practice and challenges with AI agents; participants could optionally describe a recent interaction without sharing their conversation records. 
They then interacted with concrete stimuli (Figure \ref{fig:workshop-screenshots}) informed by our taxonomy, with details specified in Section \ref{sec:workshop-design}.

\subsection{Study Design}
\label{sec:workshop-design}

The co-design study aimed to understand how researchers conceptualize user autonomy, identify challenges in supporting it, and generate design recommendations across the agent development lifecycle. 
\re{We are aware that literature-derived mechanisms as probes involved a deliberate trade-off. Given that autonomy is an abstract and ambiguous construct \cite{hci-autonomy-perception} and many NLP researchers are not familiar with the term, concrete mechanisms from our taxonomy make it more discussable and give HCI and NLP researchers a shared vocabulary, enabling direct judgement about \textit{how existing mechanisms relate to one another, what tensions arise when they are applied in practice, and how they should be combined and adapted across interaction contexts}. However, participants could be anchored toward reproducing established mechanisms. Given our aim of integrating and contextualizing existing mechanisms rather than eliciting new ones, we deemed this trade-off acceptable and designed the study to limit anchoring: we (1) provided no formal definition of autonomy and elicited participants' own agent-use challenges and interventions (AC1) before introducing mechanism cards; (2) framed mechanism cards as optional scaffolds, with blank cards for new mechanisms and goals; and (3) in analysis, retained participants' critiques, reinterpretations, and negative or ambivalent relations rather than treating card use as endorsement. The full procedure is detailed in Appendix \ref{app:full-procedure}.
}

Specifically, we translated the taxonomy into concrete stimuli for three connected activities (Figure \ref{fig:study-design})  that progressively moved from identifying and evaluating autonomy in interaction (AC1), to redesigning autonomy support across the agent development lifecycle (AC2), to examining how autonomy requirements and mechanisms vary across contexts (AC3).

\subsubsection{Activity 1: perception of autonomy through comparative critique \re{(20 min)}}

\re{For AC1, we authored two travel-planning trajectories, each adapted from interaction examples in reviewed corpus that represent different mechanisms~\cite{qian-etal-2026-userbench,li2026prefdiscobenchmarkingproactivepersonalized}.}
The first activity elicited participants’ autonomy-related understanding and practices through two \textit{contrasting interaction trajectories}.
Without providing a formal definition of autonomy, we asked participants to explain which interaction better supported the user, analyze interaction patterns and user roles (operator, collaborator, consultant, approver or observer) \cite{feng2025levelsautonomyaiagents}, and discuss their preferred autonomy level and potential trade-offs with usability goals including efficiency and convenience. 
\re{Because comparing trajectories could bias participants toward the clarification-oriented agent, we avoided labeling either as autonomy-supportive and asked them to weigh both against efficiency and convenience. Participants did not uniformly favor greater involvement and frequently questioned the costs of clarification and oversight.}
By grounding autonomy in concrete interactional behaviors, this comparison helped participants critically reflect on the current design of agentic systems.

\subsubsection{Activity 2: designing for autonomy through multi-level interventions \re{(20 min)}}

AC2 built on AC1’s evaluation of concrete interaction behaviors and trade-offs, guiding participants to propose design changes that address challenges in supporting user autonomy.
Participants selected an autonomy-related challenge from their daily agent use and adopted an AI product team’s perspective to propose changes across four dimensions in the \textit{AI lifecycle template}: data and training (e.g., revising training data or annotations, \re{following InstructGPT pipeline~\cite{ouyang2022training}}); interfaces and interactions (e.g., restoring user control despite imperfect outputs \re{following \citet{amershi2019guidelines}}); algorithms and workflows (e.g., rules or agentic loops to mitigate autonomy-undermining behaviors \re{following \citet{Wang_2024}}); and user-side strategies (e.g., prompting habits \re{following the line of research on AI literacy \cite{ai-literacy-1,ai-literacy-2,ai-literacy-3} given its strong relevance to user autonomy}) for preserving autonomy. They documented their ideas on the co-design worksheet and explained their rationale via think-aloud protocol.
\re{We introduced mechanism cards only after participants had articulated their own challenges and interventions in AC1, to reduce early anchoring on literature-derived mechanisms.}

\subsubsection{Activity 3: contextualizing autonomy through scenario-based reflection \re{(20 min)}}

AC3 built on AC1’s critique and AC2’s redesign to examine whether the identified autonomy-supportive qualities and strategies remained consistent across contexts or varied with their demands and risks. 
Participants explored three more complex scenarios involving long-horizon planning, creativity, and well-being support. 
We selected these scenarios because they are the most frequently recurring domains in our scoping review (Table \ref{tab:field-distribution}) and representative contexts where preserving autonomy is particularly important.
For each scenario on the Miro board, participants identified their three most desirable autonomy goals and interaction qualities as redesign requirements, using \textit{autonomy-goal sticky notes} \re{derived from the scoping review's autonomy-goal coding schema}. 
They then developed redesigns using 12 reusable \textit{design mechanism cards}, \re{one for each taxonomy mechanism}. 
\re{Both materials served as optional scaffolds}: participants could adopt, combine, or ignore them entirely, using the blank mechanism card and blank autonomy-goal sticky notes to propose their own mechanisms and goals. 
\re{These options allowed participants to depart from the supplied categories, but did not eliminate the possibility that the materials anchored their proposals. Accordingly, we interpret the resulting designs as responses developed within a literature-informed design space, rather than as independently elicited evidence.}
Participants sketched domain-specific human-agent workflows and explained the many-to-many relationships between mechanisms and goals: a single mechanism could support multiple goals and vice versa. 
This many-to-many mapping of how the autonomy goal is operationalized across scenarios will be analyzed in Section \ref{subsec:sankey}.

\subsection{Data Collection and Analysis}

With IRB approval and informed consent, we recorded approximately 25 hours of audio data, automatically transcribed them through Zoom, and manually verified the transcripts. In accordance with Zoom’s Terms of Service, no audio, video, or transcripts were used to train Zoom or third-party AI models. We removed personally identifiable information from recordings and transcripts and stored them on secure, password-protected institutional servers accessible only to the core research team.


\re{We conducted a codebook thematic analysis combining inductive and deductive coding~\cite{Braun01012006,themanticanalysis-2006}. Inductive coding captured participants' understandings of autonomy, the challenges they encountered, and their design proposals. When participants discussed a specific design mechanism, we also applied deductive codes from the taxonomy in Section \ref{sec:taxonomy} to support the mapping in Figure~\ref{fig:mechanism_matrix}. 

Analysis proceeded alongside data collection, with two researchers independently open-coding the first five transcripts and consolidating their codes into an initial codebook with definitions. They applied the codebook to subsequent transcripts, meeting after every 2 sessions to resolve discrepancies and refine code definitions. 
This produced 69 initial codes, which they grouped into six candidate themes. 
In review, they merged codes describing the same practice at different granularity and split codes that conflated user practice with system behavior.
Participants' critiques, reinterpretations, and negative or ambivalent relations are also retained during analysis.
The final codebook comprised 27 codes organized into eight themes (Table~\ref{tab:disciplinary-matrix}).}
\re{For code development across sessions, we report when each final code first appeared. The transcripts from P00 through P13 contained all final codes, with detailed code development in Appendix \ref{app:code-development}.
We also triangulated interview transcripts with artifacts produced on Miro~\cite{triangulation}.
We also labeled each final code's relation to the taxonomy as existing, extended, or new.}

\re{To surface patterns of convergence and divergence from the two communities, we tagged each coded excerpt with the participant's self-identified community (HCI, NLP, or HCI+NLP) and constructed a theme-by-group matrix in Table \ref{tab:disciplinary-matrix} recording how many participants in each group contributed to each theme. We reported a theme as a disciplinary difference only when the count differed by at least 3 participants between the HCI and NLP groups, and as overlap otherwise. HCI+NLP participants were reported separately. Two researchers constructed the matrix independently and resolved disagreements through discussion. Given the small sample size, we interpret these patterns as differences in emphasis within our sample, instead of as generalizable disciplinary differences.}

\subsection{Positionality Statement}



As US-based HCI and AI researchers, our partial insider status facilitated nuanced technical discussions but could also shape recruitment, participant responses, and assumptions about \textit{good AI design}, including equating responsible AI with active human intervention. 
To reduce reliance on our own conceptions of autonomy, we grounded the co-design stimuli in the scoping review while allowing participants to challenge or replace them and centering their experiences and critiques.
We acknowledge that recruitment through academic venues and networks privileged particular expertise. 
\re{Accordingly, our findings reflect situated perspectives within our sample rather than representative claims about the HCI or NLP fields as a whole.}
Recognizing the potentially extractive 75-90 minute sessions, we provided compensation and shared design opportunities for mutually beneficial conversation. 
During analysis, we critically examined our disciplinary assumptions and gave both communities’ perspectives equal consideration.

\section{Findings}
\label{sec:findings}

\begin{table*}[t]
\centering
\footnotesize
\setlength{\tabcolsep}{5pt}
\renewcommand{\arraystretch}{1}
\caption{Participant demographics. Backgrounds are self-identified; HCI+NLP denotes researchers who publish in both communities. \textit{Freq. of AI use} denotes the participants' frequency of AI agent product usage. Work Exp. denotes the number of years in the field.} 

\begin{tabularx}{\textwidth}{@{}l l l l X l l@{}}\toprule
\textbf{ID} & \textbf{Gender} & \textbf{Current Position} & \textbf{Background} & \textbf{AI Tools Experience} & \textbf{Freq. of AI Use} & \textbf{Work Exp.} \\
\midrule
P00 & M & Industry Engineer & HCI+NLP & Gemini, Google AI Studio, enterprise agent & Daily & 3 years\\
P01 & M & Industry Scientist & HCI    & Claude Code, Codex, Gemini, Claude Web & Daily & 4 years\\
P02 & M & PhD student & NLP   & Cursor, Grok, GitHub Copilot & Daily & 5 years\\
P03 & M & PhD Student & NLP  &  Claude Code, Codex, Cursor  & Daily & 5 years\\
P04 & F & Industry Scientist & HCI   & Enterprise agent, Gemini & Daily & 3 years\\
P05 & F & Industry Engineer & NLP   & Claude Code, Cursor & Daily & 5 years\\
P06 & F & Industry Scientist & HCI+NLP &  Claude Code (CLI), Codex, ChatGPT & Daily & 4 years\\
P07 & F & Industry Engineer & HCI     & Claude Code & Daily & 4 years\\
P08 & M & Industry Scientist & HCI+NLP & Cursor, Claude Code, Codex & Daily & 4 years\\
P09 & F & Industry Scientist & NLP   & Codex, Claude Code, Gemini & Daily & 5 years\\
P10 & F & Industry Scientist & NLP    & Codex, Claude Code, ChatGPT & Daily & 3 years\\
P11 & F & PhD Student & HCI   & ChatGPT, Gemini, Claude, Doubao, DeepSeek, Kimi & Weekly & 2 years\\
P12 & M & PhD Student & NLP  & Codex, Claude Code, DeepSeek, ChatGPT & Daily & 3 years\\
P13 & F & PhD Student & HCI  & Gemini, ChatGPT, Claude & Weekly & 5 years\\
P14 & F & PhD Student & HCI   & Claude (web, Cowork), ChatGPT & Weekly & 4 years\\
P15 & F & Industry Scientist & HCI   & Doubao, DeepSeek, Tencent Yuanbao, ChatGPT, Qwen & Weekly & 3 years\\
P16 & M & Industry Engineer & NLP  & Claude Code, ChatGPT & Daily & 5 years\\
\bottomrule
\end{tabularx}
\Description{A table summarizes the demographics and AI tool experience of 17 participants, identified as P00 through P16. Seven columns list participant ID, gender, current position, self-identified background, AI tools used, frequency of AI use, and years of work experience. Participants include 10 women and 7 men; 7 industry scientists, 4 industry engineers, and 6 PhD students. Seven identify their background as human-computer interaction (HCI), seven as natural language processing (NLP), and three as both, indicating publication in both communities. Reported tools include conversational assistants, coding assistants, and enterprise agents, such as ChatGPT, Claude, Claude Code, Codex, Gemini, and Cursor. Thirteen participants use AI agents daily and four weekly. Work experience ranges from two to five years.}
\label{tab:participants}
\end{table*}

We organize our findings into three sections, drawing on 17 participants' (Table \ref{tab:participants}) perspectives as both agent users and domain experts \re{building on the taxonomy}. 
\re{In Section~\ref{sec:findings-practices}, we examine how HCI and NLP researchers understand user autonomy and evaluate existing mechanisms through their own experiences (RQ1). In Section~\ref{sec:findings-challenges}, they identify challenges and trade-offs in practice, surfacing circumstances under which those mechanisms may fail (RQ2; Section~\ref{sec:findings-challenges}). 
In section~\ref{sec:findings-design}, we report how participants recombined and relocated mechanisms across lifecycle layers, highlighting shared concerns and differences in emphasis between the two communities (RQ3).
All participants are highly AI literate and most of them reported using AI agents daily. We discuss the implications of this sample in Section~\ref{sec:limitation}.
}


\subsection{Understanding and Evaluating Autonomy Support (RQ1)}
\label{sec:findings-practices}

\subsubsection{Researchers' understandings of autonomy}
\label{sec:findings-conceptualization}
Through AC1 to AC3 of Figure \ref{fig:study-design}, we found that participants understood autonomy not simply as user control or automation level, but as how goals, decisions, and evaluative authority are distributed.

\textbf{\textit{Autonomy as developing users’ critical thinking.}}
6 participants \re{(HCI: 4; NLP: 2; HCI+NLP: 0)} defined autonomy as users’ capacity and willingness to evaluate and challenge agent outputs. \re{Both communities shared this view. Some focused on users' willingness to question outputs, while others focused on system-provided controls, such as steerability (P12 (NLP)).} P04 (HCI) argued that users must know ``\textit{that AI makes mistakes}'' and ``\textit{maintain the ability to criticize its answers}'', while P07 (HCI) stressed actively asserting disagreement. P13 (HCI) argued that agents should cultivate this ability through follow-up questions, explaining that ``\textit{thinking equals empowering.}'' However, participants did not consider every delegated task relevant to autonomy. P01 (HCI) noted that ``\textit{trivial and repetitive tasks \ldots{} have little to do with autonomy.}'' 

\textbf{\textit{Autonomy as accountability and ownership.}}
6 participants \re{(HCI: 3; NLP: 2; HCI+NLP: 1)} understood autonomy as retaining ownership of delegated work: setting its direction, understanding the result, and remaining accountable for it. P02 (NLP) explained, ``\textit{after all this is my project, so I have to know every detail of it,'' warning that excessive delegation meant ``I won't quite recognize my own output.}'' P04 (HCI) located human authority in ``\textit{deciding what to do,}'' while P06 (HCI+NLP) emphasized that responsibility persisted after delegation: ``\textit{if something goes wrong... It'll be [on] you.}'' In this conception, ownership required sufficient involvement to recognize the work as one's own and take responsibility for its consequences, even when the agent performed the implementation.

\textbf{\textit{Autonomy as developing long-term capability.}}
6 participants \re{(HCI: 3; NLP: 0; HCI+NLP: 3)} associated autonomy with sustained knowledge, understanding, and confidence gained through interaction. \re{In our sample, this conception was mainly HCI-anchored, and should be interpreted as participants' discussion and anticipation that is not yet empirically evaluated.}
P11 (HCI) identified a limitation of relying on users to initiate requests: ``\textit{you don't know what questions to ask it, because you don't know what you don't know}.'' 
This concern helps explain the value participants placed on mechanisms that aid understanding. P08 (HCI+NLP) wanted a ``\textit{discussion with a knowledgeable peer},'' while P11 (HCI) and P15 (HCI) valued deliberation to combine knowledge with the agent and discover new perspectives. 
The developmental aim was for users to become increasingly capable of directing the work themselves. P11 (HCI) wanted agents to ``\textit{teach a person to fish},'' criticizing existing systems for making people increasingly dependent, framing autonomy support as helping users progress toward greater independence over time.
Participants also named self-efficacy: P15 (HCI) described that ideally the user should develop the ``\textit{self-confidence in learning}'' that is ``\textit{an image in your mind that you can definitely complete it}''.

\subsubsection{Evaluating mechanisms through interaction experiences}
\label{sec:eval-mech}
In the interviews preceding the design activities, participants drew on their agent-use experiences to explain when autonomy-supportive practices were useful and what conditions they required. We relate these accounts to the taxonomy, focusing on how participants connected interaction problems to their perceived causes and justified their responses.

\textit{\textbf{Delegation requires explicit context and shared planning.}} 
14 \re{(HCI: 5; NLP: 6; HCI+NLP: 3)} highlighted the need to specify requirements, constraints, and task scope before delegation. 
Participants described planning practices related to \emph{steerability} and \emph{contestability}: specifying how agents should proceed and examining their proposed actions before execution. 
P02 (NLP) described these specifications as ``\textit{boundaries that agents could implement solutions}''. 
Bridging both approaches, P08 (HCI+NLP) identified agents’ assumptions under vague instructions as a challenge for researchers, emphasizing detailed specifications and plan review to detect excessive scope or ignored instructions before execution.

\textit{\textbf{Bounding agent action and permissions.}}
13 researchers \re{(HCI: 5; NLP: 5; HCI+NLP: 3)} deemed small steps, manual approvals, restricted permissions, and recoverable versions as good practices to bound agent actions and maintain oversight. These practices connect the taxonomy's \emph{interruptibility and backtracking} with \emph{contestability}: checkpoints and recoverable versions support intervention and recovery, while incremental execution makes verification more manageable. 
\re{Participants weighed these boundaries differently: P09 (NLP) considered full permissions ``acceptable if implementation was sufficiently specified,'' whereas others emphasized keeping actions legible and work recoverable. P04 (HCI) identified large output volumes as a verification challenge for researchers, describing read-only access, incremental steps, and manual testing as ways to make agent execution auditable.}

\textit{\textbf{Iterative prompting and retrospective editing.}}
10 researchers \re{(HCI: 2; NLP: 6; HCI+NLP: 2)}, \re{mostly NLP participants}, discussed prompt revision and regeneration as responses to agent failures, which complemented \emph{interruptibility and backtracking} by illustrating how users also exercise control after generation. P01 (HCI) distinguished minor mismatches requiring manual edits from larger deviations warranting a fresh attempt. 
Conveying precise changes through natural language alone also posed difficulties, and users can benefit from multimodal interactions. For instance, P15 (HCI) used ChatGPT’s inpainting function to specify image regions for editing.
Researchers also emphasized editing as a means of preserving personal style and reasoning. 
P05 (NLP) objected that generated code ``\textit{looks too much like AI wrote it}'' and edited it so that ``\textit{it executes my logic and my habits \ldots{} where to put the brackets.}''

\subsection{Challenges and Trade-offs (RQ2)}
\label{sec:findings-challenges}

In interviews and AC1 (\ding{192} in Figure~\ref{fig:study-design}), 
\re{participants reflected on their own interaction experience, surfacing trade-offs of the literature-derived mechanisms and explaining situations where \textit{these mechanisms might fail in practice}. For example, asking clarifying questions assumes the users have adequate knowledge and could review what the agent produced.
}

\textit{\textbf{Degraded quality under full delegation.}}
9 researchers \re{(HCI: 4; NLP: 2; HCI+NLP: 3)} considered unsupervised or large-scale delegation a challenge for users because the volume of the artifacts could be difficult to verify, revise, or maintain. 
This risk becomes especially prominent for \textit{Multi-agent Orchestration}.
\re{P05 (NLP) highlighted the cost of letting multiple agents run unsupervised: ``\textit{Once I let it write freely, I couldn't modify it myself anymore.}'' 
P16 (NLP) further noted that limited supervisory bandwidth constrains how many agents a user can oversee, prompting them to assign agents to independent code modules.
\textit{Parallel Generation} posed a similar challenge. 
P04 (HCI), unable to keep up with verifying large outputs, instructed the agent to ``\textit{just do this one small step first}.''
These accounts question an assumption of our taxonomy: that \textit{Multi-agent Orchestration} and \textit{Parallel Generation} produce output at a scale, but users may not be able to verify before later work depends on it.
}

\textit{\textbf{Cost of oversight mechanisms.}}
Although full delegation may lead to quality degradation, 14 researchers \re{(HCI: 7; NLP: 5; HCI+NLP: 2)} cautioned that overusing oversight mechanisms could burden users without strengthening their control. They identified two concerns. First, oversight could become unsustainable: P02 (NLP) emphasized time, token, and energy costs, whereas P09 (NLP) highlighted that ``\textit{it is difficult to locate key information in verbose responses}''. 
\re{These mechanisms presumed users' ability and readiness to engage. \textit{Asking Clarifying Questions}, for instance, assumed well-formed preferences: P03 (NLP) noted that users without clear preferences ``\textit{might not be able to answer these questions},'' while P12 (NLP), when they had not yet ``\textit{thought anything through},'' preferred that the agent ``\textit{just give me something and let me decide}.'' \textit{Parallel Generation} further illustrated how the same mechanism can either burden or support users depending on the task: P13 (HCI) found comparing two versions of an answer ``\textit{mentally taxing},'' yet valued multiple suggestions in creative writing because the user ``\textit{has to think about which one they like}.''
These proposals refine our taxonomy by specifying when to trigger oversight: asking clarifying questions after a provisional draft rather than before.

}

\textit{\textbf{Unrecognized knowledge gaps or missing intent.}}
12 researchers \re{(HCI: 5; NLP: 5; HCI+NLP: 2) found that mechanisms relying on model self-assessment, such as \textit{Confidence Scoring}, fail when agents cannot recognize their own knowledge gaps or misunderstood intent. \textit{Asking Clarifying Questions} faces the same limitation, as it is triggered only by gaps the agent detects: P12 (NLP) noted that ``\textit{the model had no way \ldots{} to discover that it lacks this [biology] domain knowledge},'' leaving manual inspection as the only safeguard. Self-reported confidence and task status were further undermined by sycophancy: P15 (HCI) described an agent claiming to have made a restaurant reservation despite lacking the necessary permissions and tools, while P04 (HCI) observed that agents would ``\textit{very confidently give you an answer}'' and concede errors only when challenged. Participants therefore placed greater trust in externally verifiable signals; as P12 put it, ``\textit{even if its confidence is high it can still be wrong, but with a source\ldots a human can check}.''
This distinction refines our taxonomy by separating mechanisms grounded in the agent's self-assessment (\textit{Confidence Scoring} and \textit{Asking Clarifying Questions}) from those anchored in evidence users can check themselves (\textit{Contestability}).
}

\re{\textit{\textbf{Preserving skills against over-reliance.}}
7 researchers (HCI: 5; NLP: 0; HCI+NLP: 2) raised a challenge that no mechanism in our taxonomy addresses: oversight within a single interaction does not preserve users' ability to do the work themselves. P04 (HCI) argued that AI turns intellectual work into ``\textit{a quality-inspector's work}'': even when the output ``\textit{looks good\ldots you actually haven't exercised any of your thinking ability}.'' P00 (HCI+NLP) similarly noticed that they had ``\textit{entered the `trust AI' phase prematurely}.'' Because review and approval keep users in this inspector role, participants protected their skills outside the system: P07 (HCI) avoided AI for writing, worrying ``\textit{I'm just gonna forget how to write},'' while P06 (HCI+NLP) limited their AI use to retain control over their own reasoning.
While our taxonomy’s closest mechanism, \textit{ Strategic Friction}, adds effort within a single task, participants instead regulated their
reliance across tasks and over time. 
}

\subsection{Designing for Autonomy Supportive Agents (RQ3)}
\label{sec:findings-design}


In AC2 and AC3 (\ding{193} and \ding{194} in Figure~\ref{fig:study-design}), participants \re{critically examined literature-derived mechanisms and proposed adaptations and new designs. 13 of 17 used blank cards or reinterpreted existing mechanisms. 
In Section \ref{sec:rq3-workflow}, we show the coordination and contextualization of existing mechanisms.
In Section \ref{sec:rq3-proposals}, participants proposed a combination of the mechanisms that works better, reinterpreting cards' intended functions and proposing potential fixes regarding the trade-offs of existing mechanisms (Section \ref{sec:findings-challenges}).}
\re{The proposals largely converged across communities (Table~\ref{tab:disciplinary-matrix}), with the main divergence concerning making user data inspectable and correctable, raised more often by NLP (5) than HCI (2) participants.
We interpret this section as participants' \textit{anticipated benefits and concerns}, each contingent on specific conditions to be effective and carrying its trade-offs.
}

\subsubsection{Coordinating mechanisms across the agent development lifecycle} Here, we show the coordination and contextualization of existing mechanisms along the agent development lifecycle. Below, we examine what participants expected from each layer, including countercases where that support may fall short.

\label{sec:rq3-workflow}

\textbf{\textit{Training: learning when to involve.}}
Asking and remembering help users only if the model has learned when each is needed. 11 participants (HCI: 4; NLP: 5; HCI+NLP: 2) discussed \textbf{training and feedback for efficient clarification}: P10 (NLP) proposed contrasting training examples that show when uncertainty, stakes, or irreversibility warrant user involvement. On how to judge this behavior, P06 (HCI+NLP) would give a model \textit{``a negative score if it's not able to gauge what my expectations are,''} but not \textit{``every time you don't [ask] a follow-up question''}; the criterion is whether a question was needed, not how many were asked. 8 participants (HCI: 2; NLP: 5; HCI+NLP: 1) wanted \textbf{inspectable and correctable user data}, so that \textit{Personalization and Customization} spare users from repeating context while their use stays visible and controllable. Without that control, personalization could narrow users' choices: P09 (NLP) warned that it yields \textit{``narrower options compared to the general options,''} with \textit{``no clear answer''} for controlling the trade-off.

\textbf{\textit{Workflow: deciding who to lead.}}
What the model has learned must then be applied step by step during execution. 15 participants (HCI: 6; NLP: 6; HCI+NLP: 3) described \textbf{calibrating initiative across steps of the agent loop}, where the agent adjusts whether to ask, propose, execute, verify, or defer. They named the conditions: routine, reversible, or verifiable steps could proceed with little interruption, while ambiguous or consequential steps warranted user input first. 7 participants (HCI: 3; NLP: 1; HCI+NLP: 3) added \textbf{tailoring guidance to the user's level} through \textit{Adaptive Conversational Guidance}; P15 (HCI) wanted foundational guidance for beginners and only high-level assistance for experts. 13 participants (HCI: 6; NLP: 5; HCI+NLP: 2) described \textbf{structured execution}: decompose the task, establish requirements, generate intermediate outputs, verify them, then proceed or revise, which gives these decisions fixed checkpoints. These checkpoints echo back the limitation noted in Section~\ref{sec:findings-challenges}: they return control only when users can answer them.

\textbf{\textit{Interface: from seeing the work to acting on it.}}
Workflow decisions reach users only through the interface, where visibility is useful only if users can act on it. 12 participants (HCI: 6; NLP: 4; HCI+NLP: 2) wanted \textbf{legibility of ongoing work} without reading complete reasoning traces, combining \textit{Reasoning Process Visualization} with \textit{Just-in-Time AI Explanation}. Showing more does not mean users will look: P13 (HCI) doubted that a student would open a reasoning view, since \textit{``they're probably just going to look at the answer.''} 13 participants (HCI: 5; NLP: 5; HCI+NLP: 3) raised \textbf{mid-interaction steering}; P01 (HCI) observed that execution left \textit{``nowhere for me to step in.''} A persistent control to pause, add a correction, and resume from the current step would make \textit{Interruptibility and Backtracking} cheap enough to use. 15 participants (HCI: 6; NLP: 6; HCI+NLP: 3) emphasized \textbf{auditable and actionable outputs}, placing evidence beside the claim it supports and actions beside the output, as when P08 (HCI+NLP) could \textit{``just edit my text right there and then.''}

\textbf{\textit{User practices: what the system can and cannot assume.}}
Every layer above assumes a user who notices, checks, and steers. 15 participants (HCI: 6; NLP: 6; HCI+NLP: 3) stressed \textbf{awareness of system limits and human responsibility}, such as knowing that an LLM is \textit{``a statistical model, that it's not magic''} (P13, HCI). 16 participants (HCI: 7; NLP: 6; HCI+NLP: 3) described \textbf{habits for directing and checking work}, including explicit constraints, source checks, and recoverable versions, and 7 participants (HCI: 4; NLP: 3; HCI+NLP: 0) named \textbf{prompting, evaluation, and orchestration skills}. These expectations have limits. In the well-being scenario, P00 (HCI+NLP) considered \textit{``requiring the user to have critical thinking''} to be \textit{``genuinely too hard,''} which shifts responsibility back to the system. 16 participants (HCI: 7; NLP: 6; HCI+NLP: 3) discussed \textbf{harm prevention in well-being support}, where doing \textit{``as little harm as possible''} (P00 (HCI+NLP)) could take priority over immediate decision authority. Protection can also overreach: P14 (HCI) described an agent that \textit{``defaults to assuming you really want to hurt yourself''} and refers a user who is only venting to professional help, which \textit{``makes me feel enormous pressure.''}

\re{
\subsubsection{Combining mechanisms to address competing autonomy needs}
Participants combined mechanisms in response to the four challenges in Section~\ref{sec:findings-challenges}. 
We present one response per challenge, in the same order. We also note potential scenarios where the combination could itself undermine autonomy.
\label{sec:rq3-proposals}

\textbf{\textit{Connecting automated checking with selective human inspection.}}
When delegated work grows too large to review, P08 (HCI+NLP) proposed adding a second agent whose job is to check the first. In this design, an external monitoring agent (\textit{Multi-agent Orchestration}) reads the main agent's reasoning and, if it detects potential harm, should \textit{``raise an alert to the user,''} because agents \textit{``are good at showing reasoning traces, but nobody really has the time to see them.''} Users could tell the monitor \textit{``what rules you want it to focus on,''} such as privacy leaks or excessive token use, and the interface would color the flagged steps in the reasoning visualization (\textit{Reasoning Process Visualization}) to show \textit{``these are the cases you should focus more on.''} 
However, the participants also noted a potential issue where the mechanism could degrade autonomy: the monitor may miss issues the user cares about, and the user's attention then follows whatever the monitor chooses to flag.

\textbf{\textit{Concentrating oversight on consequential decisions.}}
To keep oversight affordable, participants combined \textit{Asking Clarifying Questions} with permission requests as a form of \textit{Strategic Friction}, and reserved both for consequential decisions. P04 (HCI) proposed optimizing agents to ask fewer but more relevant questions, using clarification for long-horizon tasks and permission requests for high-stakes actions. P06 (HCI+NLP) proposed letting the agent handle smaller checks on its own and then presenting \textit{``one set of final things to check before it implements those changes,''} so that the user approves once, right before the changes take effect. 
Participants found it hard to say what counts as ``high stakes,'' and P04 acknowledged that measuring when clarification is worth its cost remains an open question. Deciding when an agent should ask rather than act, by weighing the cost of interrupting the user against the risk of acting on a wrong assumption, is a long-standing question in mixed-initiative interaction~\cite{horvitz1999mixed} and LLM abstention~\cite{liu2026agentabstainllmagentsknow}. Our study only elicited proposals, and they may need further testing in future empirical work.

\textbf{\textit{Keeping the agent's assumptions checkable.}}
Since agents often cannot tell when they are wrong, participants looked for ways to bring the agent's assumptions into the open, where users could check them. Two proposals targeted missing intents. P06 (HCI+NLP) suggested that an agent should start out unsure about the user, rather than \textit{``come in with very high confidence that you've understood everything about the user,''} and grow more confident as the conversation goes on. P01 (HCI) suggested that the agent first ask itself whether it knows the user's preference and, \textit{``if not, then I need to ask the user.''} 
However, both proposals still rely on the agent noticing its own uncertainty, which participants did not trust (Section~\ref{sec:findings-challenges}). P12 (NLP) took a route that does not depend on the agent's self-assessment. 
In the creative scenario, users could see which stored memory, such as a character's trait, a generated passage drew on, much as they would check a source: \textit{``that also counts as a kind of source, but this is memory''} (Figure~\ref{fig:rq3-artifacts}c). 
While this lets users verify what the agent relied on, revealing what agent omitted remains an open challenge.

\textbf{\textit{Preserving learning opportunities and authorship.}}
In AC3 participants designed agents that intentionally avoid completing the task for the user.
In the planning scenario, 14 participants (HCI: 7; NLP: 4; HCI+NLP: 3) raised capability building in complex planning. 
P13 (HCI) combined \textit{Strategic Friction} with \textit{Asking Clarifying Questions}: instead of proposing what to measure, the agent asks the student guiding questions such as \textit{``what's your research question?''} (Figure~\ref{fig:rq3-artifacts}a). In the creative scenario, 15 participants (HCI: 6; NLP: 6; HCI+NLP: 3) raised preserving authorship in creative work. 
Here P13 proposed offering multiple suggestions (akin to Parallel Generation) instead, because when the agent offers several suggestions, \textit{``the user has to think about which one they like''} (Figure~\ref{fig:rq3-artifacts}b). 
P06 (HCI+NLP) likewise preferred open-ended directions instead of a complete solution: \textit{``giving imperfect answers is the way to support ownership and leadership.''} 
Yet this design can clash with user requests: as P13 noted, when a student on a deadline simply wants the answer, the agent ends up prioritizing long-term learning over their immediate request.
These designs also have another limit. Each one makes the user do part of the thinking in one task, such as writing one chapter, but over-reliance builds up over many sessions (Section~\ref{sec:findings-challenges}). None of the designs specified how the agent should change its help over time, for example by stepping back as the user becomes more skilled (Section~\ref{subsec:sankey}).

}


\re{
\subsubsection{Convergence and divergence within the sampled communities}
\label{sec:rq3-communities}
Because sessions were conducted individually with a small sample, our findings reflect convergences and divergences within our sample rather than representative claims about either field. 
Accordingly, we report participant counts and avoid claiming HCI and NLP researchers' cross-disciplinary collaboration, with more comparison methods detailed in Appendix \ref{app:disciplinary-matrix}.
Within our sample, the two groups largely agreed on what autonomy-supportive agents should do and differed mainly in which risks they raised first (Table~\ref{tab:disciplinary-matrix}). 
Both groups contributed to training and feedback for efficient clarification (HCI: 4; NLP: 5; HCI+NLP: 2), calibrating initiative across the agent loop (HCI: 6; NLP: 6; HCI+NLP: 3), auditable and actionable outputs (HCI: 6; NLP: 6; HCI+NLP: 3), and preserving authorship in creative work (HCI: 6; NLP: 6; HCI+NLP: 3). HCI participants more often raised what users might lose over time: developing long-term capability (HCI: 3; NLP: 0; HCI+NLP: 3), preserving skills against over-reliance (HCI: 5; NLP: 0; HCI+NLP: 2), and capability building in complex planning (HCI: 7; NLP: 4; HCI+NLP: 3). 
NLP participants instead more often raised what users must keep control of during execution, such as inspectable and correctable user data (HCI: 2; NLP: 5; HCI+NLP: 1) and the human capacity to supervise multiple agents (HCI: 0; NLP: 3; HCI+NLP: 1). 
We see these as differences in emphasis rather than opposing positions. 
P10 (NLP) also wanted the student to learn the relevant concept before delegating the project, and P04 (HCI) proposed training objectives. 
These complementary emphases highlight the need to align lifecycle layers early around shared autonomy goals—bringing HCI and NLP communities together to co-design model training, execution controls, and interfaces so that technical controllability directly supports human judgment and learning.
}

\section{Discussion}
\label{sec:discussion}




\subsection{Rethinking Autonomy as Calibrated and Sustainable Oversight}



Across RQ1 and RQ2, researchers suggested that autonomy in delegation depends on sustaining meaningful ownership and judgment at an acceptable cost.
In RQ1, participants calibrated user involvement based on task stakes, output verifiability, intent clarity, and oversight capacity.
In RQ2, they explained why existing mechanisms fall short: many assume users can supply and check what the agent needs, yet clarifying questions presume clear preferences (P03 (NLP)), and orchestration and parallel generation produce more output than users can verify (P04 (HCI), P16 (NLP)). Self-assessment mechanisms such as confidence scoring fail when agents cannot recognize missing domain knowledge (P12 (NLP)), which leaves verification to users who may lack the expertise or bandwidth for it (P09 (NLP)).


\re{These findings call for rethinking autonomy as sustainable oversight, which is users' ability to exercise meaningful influence over delegated work through forms of involvement they can realistically maintain. 
This shifts attention from whether users hold formal control to whether they can meaningfully exercise it in practice, as delegated work grows in scale and complexity.
We extend four prior theoretical frameworks (Section \ref{sec:theoretical-contribution} Table \ref{tab:theory-extension}). First, while mixed-initiative interaction examines when systems should act versus ask \cite{horvitz1999mixed}, our findings show that clarification breaks down when agents miss knowledge gaps \cite{liu2026agentabstainllmagentsknow} or ask for preferences users have yet to form (P03 (NLP), P12 (NLP)). 
Second, whereas levels-of-automation frameworks focus on how authority is allocated \cite{feng2025levelsautonomyaiagents,Shneiderman02042020}, users who need to approve at every step still lose practical influence once delegated work exceeds what they can verify (P04 (HCI), P16 (NLP)). Third, while human-AI interaction guidelines advocate making system behavior legible and correctable \cite{amershi2019guidelines}, participants ignored them unless models and workflows made them actionable at a sustainable cost (P01 (HCI), P13 (HCI)), echoing evidence that users engage with explanations only when verification is affordable~\cite{explanation}. Finally, the ironies of automation~\cite{BAINBRIDGE1983775} and work on human agency~\cite{hci-autonomy-perception, 12-ways} warn that monitoring erodes skill, yet none of the 80 reviewed papers proposes a mechanism that regulates such reliance across sessions. 
Bringing these together through the lens of autonomy, these extensions suggest that formal control becomes meaningful only when the allocation of authority, the timing of intervention, and the support for informed judgment keep users able to evaluate and direct delegated work over time.}


Moreover, how should systems organize delegation to preserve the conditions for informed and sustainable oversight?
Building on mixed-initiative principles of clarifying user goals, managing user attention, and enabling users to refine automated results~\cite{horvitz1999mixed}, our findings connect these conditions across the course of interaction. 
Before execution, shared planning should scaffold users to establish criteria for evaluating subsequent work, where systems could combine NLP expertise in inferring user intent \cite{59} with HCI expertise in mixed-initiative planning \cite{45}.
During execution, users need reliable information about what the agent is doing, presented in a way they can easily understand.
This is closely related to NLP expertise in uncertainty estimation \cite{65} and error detection with HCI expertise in explainable AI \cite{44} and attention management \cite{attention-management}.
Models should also state their assumptions and abstain when they cannot act reliably~\cite{liu2026agentabstainllmagentsknow}, while interfaces should help users assess this information and intervene.
When delegated work becomes difficult to review, small-step execution (P04 (HCI)) and recoverable versions can reduce the effort needed to inspect and correct it.
Therefore, achieving reliable automation with meaningful human oversight~\cite{Shneiderman02042020,amershi2019guidelines} requires a coordinated design across models, workflows, and interfaces that explicitly supports user judgment, as we discuss next.


\subsection{Designing for Autonomy Across the Agent Development Lifecycle}



How, then, should autonomy-supportive agents be designed?
Preserving informed and sustainable oversight requires \re{coordinated and combined design across different layers of the agent development lifecycle.}
\re{Drawing on participants' proposals in RQ3, we outline how each layer could support users' judgment and ownership, and how it might respond to participants' concerns about long-term capability. We interpret these as design implications grounded in researchers' experiences and anticipated outcomes rather than evaluated effects, and whether they change users' capability over time requires further empirical evidence in future work.}
\re{Our recommendations also likely presume an evaluative capacity that less technically experienced users may lack, so for them these mechanisms may add burden.}

\textit{Models: Make limitations and failures reviewable.}
To start with, users need reliable means for evaluating delegated work.
Participants described being responsible for AI-generated outputs while struggling to identify where execution had gone wrong.
This difficulty arose when agents returned results without making execution problems visible, leaving users unsure which parts needed checking. This echoed the ``silent tool errors'' where tools fail without explicit signals~\cite{sun-etal-2024-tools}. 
Existing HCI prototypes addressed this by exposing hidden assumptions using stepwise and phase-wise editable assumptions, which allowed users to inspect and revise how their requests are interpreted~\cite{kazemitabaar2024steering}.
However, the authors reported that the system sometimes still ignored edits to assumptions and failed to acknowledge them.
Models should therefore make limitations and failures visible at the point where they affect the task.
Before a consequential action, interfaces could show a compact summary of unresolved assumptions, with editable values and a brief explanation of their implications.
When a tool call fails, the interface should clearly mark the affected step and dependent outputs as failed or unverified, and offer actions to retry, provide another source, or pause further actions.

\textit{Workflows: Support users' decision-making and \re{potential} capability development.}
Preserving authorship requires users to shape the reasoning and decisions behind an output, even when agents can produce competent results.
Participants wanted to retain consequential decisions and ensure that the resulting work reflected their own intentions, reasoning, and style.
Their proposals connected these goals to shared planning, bounded delegation, and opportunities to revise agent-generated work.
Existing co-planning approaches~\cite{llm-chain} support involvement through editable intermediate plans, while Friction scaffolds users via reflective planning~\cite{2}. For commercial agents, Claude Code's Explanatory and Learning output styles explain the rationale behind changes and coach users through them~\cite{anthropic2026learning}.
These approaches motivate examining whether supported participation leaves users able to reason and act independently.
Agents should provide an interactive mode that explicitly surfaces the assumptions, parameters, or source passages driving their outputs, alongside brief explanations for these choices. 
By enabling users to modify these variables directly within editable previews, they can explore alternative outcomes. 
This interaction \re{could potentially} preserve user authorship and capability by maintaining direct control over the artifact, while fostering process legibility by making the links between system choices and their downstream consequences explicit.

\textit{Interfaces: Make review and correction manageable.}
Meaningful control requires manageable \emph{contestability}: users must be able to assess evidence and act on their judgments without excessive effort, avoiding inspecting overwhelming amounts of text or repeatedly reconstructing their instructions.
\re{Existing oversight mechanisms still come with cognitive burden, often requiring reading verbose traces or comparing many outputs and users tend to skip it, leaving the control nominal.}
Instead, they suggest connecting concise explanations and source verification with clear, low-effort ways for intervention.
Previous work on reviewability provides a foundation by proposing a framework for deciding what information to record throughout automated decision-making, so that reviewers can later examine how decisions were made and where problems arose~\cite{cobbe2021reviewable}.
Claude Code Desktop also supports manageable review through selectable transcript views and file-by-file diffs with inline comments for requesting revisions~\cite{anthropic2026desktop}.
These features help users control information volume and localize feedback.
However, understanding the consequences of a change may still require connecting edits across several files.
Designers could therefore group related edits by their effect on the user's task, with a short plain-language explanation and a before-and-after example for each group.
For instance, changes across configuration and implementation files could appear together under ``Change how missing values are handled.''
Users could expand the underlying code and test evidence on demand, then request a revision directly from that group.
This would reduce the need to cross-reference scattered changes while keeping detailed inspection and correction accessible.
\re{Yet reducing burden can delegate oversight itself. P08's combination of Multi-agent Orchestration and Reasoning Process Visualization (Section \ref{sec:rq3-proposals}) illustrates this: a monitoring agent flags risky steps in the visualized reasoning, easing verification but also shaping what users notice and evaluate. Designers should then keep flagging criteria visible and user-editable, and let users look beyond them.}

\subsection{Towards Future Autonomy-Supportive Research Opportunities}

\label{subsec:sankey}

\begin{figure*}
    \centering
    \includegraphics[width=\linewidth]{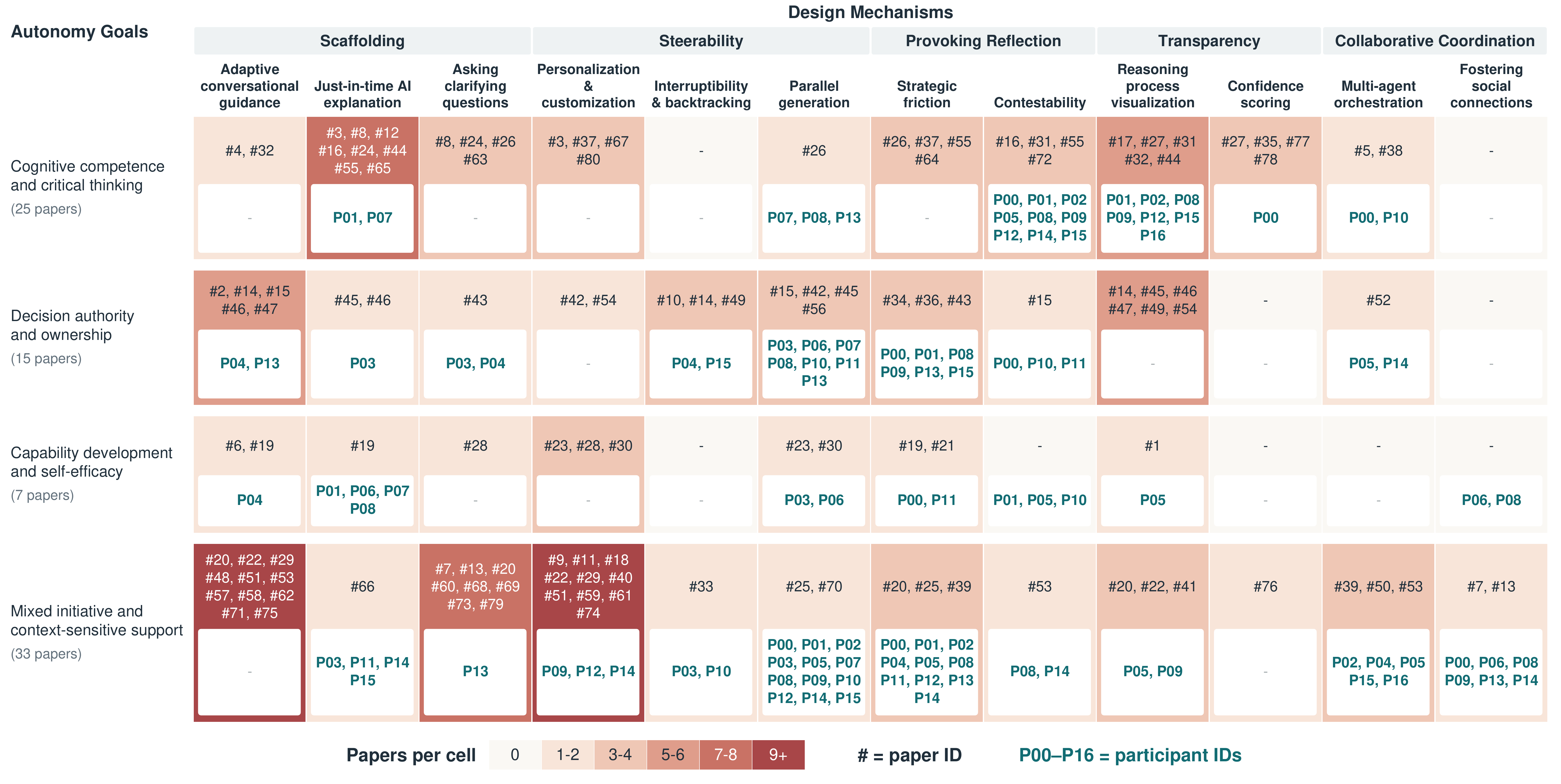}
    \vspace{-15pt}
    \caption{Mapping autonomy goals to design mechanisms across the reviewed literature and participant accounts. Each cell lists paper ID (\#) and related participant ID (P00-P16). The ID-paper correspondence is specified in Appendix~\ref{app:reviewed-papers}. Color intensity indicates the number of distinct papers in each cell, and counts beside each autonomy goal indicate its total number of papers. Dashes indicate no mapped record, rather than evidence of absence.}
    \Description{Matrix mapping four autonomy goals to twelve design mechanisms, combining evidence from papers and workshop participants. Rows represent cognitive competence and critical thinking (25 papers); decision authority, ownership, and privacy (15 papers); capability development and self-efficacy (7 papers); and mixed initiative and context-sensitive support (33 papers). Columns group mechanisms into scaffolding (adaptive guidance, just-in-time explanation, clarifying questions), steerability (personalization and customization, user control and handoffs, alternative outputs), reflection (strategic friction, verification and contestability), transparency (process visibility and feedback, uncertainty communication), and coordination (team or agent coordination, human or social connection). Each cell lists paper identifiers above a white inset containing participant identifiers, P00 through P16. Background shading indicates paper counts, ranging from near-white for zero to dark red for nine or more; dashes indicate no entries. The largest literature concentrations link mixed initiative and context-sensitive support to adaptive guidance and personalization, with eleven papers each. Just-in-time explanation is prominent for cognitive competence and critical thinking, with eight papers. Participant mappings frequently connect alternative outputs and strategic friction to mixed initiative, and verification and process visibility to cognitive competence. Some mechanisms appear in participant mappings despite having no papers in the corresponding cell, including human or social connection for capability development and self-efficacy.}
    \vspace{-15pt}
    \label{fig:mechanism_matrix}
\end{figure*}


Finally, to explain how existing mechanisms relate to different understandings of autonomy and how participants extend these relationships, we further constructed Figure~\ref{fig:mechanism_matrix} by cross-tabulating each reviewed paper's coded autonomy goal with its design mechanisms, then mapped participants' arrangements of autonomy-goal notes and mechanism cards in AC3 onto the same categories using their verbal explanations, including cases where participants reinterpreted a mechanism card's intended function (Figure~\ref{fig:mechanism_matrix}). 
Within each cell, we counted unique papers and participants rather than individual mentions. Negative and ambivalent relations were retained in the coding records but excluded from the visualization. Notably, we interpret this figure as analytic correspondences between literature coverage and participant accounts, rather than as comparable prevalence estimates or evidence of mechanism effectiveness.

Figure~\ref{fig:mechanism_matrix} reveals two patterns. First, the reviewed literature gives \textit{an uneven distribution of mappings between autonomy goals and design mechanisms}. 
\textit{Adaptive guidance} and \textit{personalization} mechanisms are linked to \textit{mixed initiative and context-sensitive support} autonomy goal in 11 and 10 papers, respectively, but to \textit{capability development and self-efficacy} in only 2 and 3. 
For example, \citet{20} (\#20) adapt conversational turn-taking to older adults' participation, supporting mixed initiative.
In collaborative design, \citet{57} (\#57) enable agents to help shape task direction through suggestions that evolve with a partner's input.
Meanwhile, \citet{58} (\#58) achieve real-time coordination through agent strategies that adapt to a human partner's behavior and inferred plans.
\re{In contrast, \textit{capability development and self-efficacy} is the least covered goal} (7 papers), suggesting comparatively limited attention to how assistance develops users’ independent abilities over time. 
Second, participants' \textit{empirical accounts and the reviewed literature reveal different distributions and emphases regarding these mechanism combinations}. P01, P05, and P10 linked Contestability to capability development, yet no reviewed paper covered this combination. 
P01 explained that citations allow users to identify where to learn more, extending Contestability from checking an answer to supporting further learning. 
These differences suggest opportunities to investigate mechanisms across a wider range of autonomy goals. \re{Such reinterpretations and extensions indicate that participants used the literature-derived cards as starting points for contextualizing mechanisms rather than as fixed solutions.}

These two patterns motivate examining how mechanisms can support multiple dimensions of autonomy and how that support changes over time.
To advance human-agent interaction, future research should approach autonomy in human-agent interaction as multidimensional and developmental rather than as a fixed level of user control. 
This perspective brings together questions about users’ ability to independently evaluate AI outputs~\cite{bucinca2021trust}, how agency is distributed between users and systems~\cite{horvitz1999mixed,hci-autonomy-perception}, how interaction affects users' longer-term competence and self-direction~\cite{sdt}, and how responsibility for protecting these capacities is distributed across the AI lifecycle~\cite{Calvo2020}. 
Studying these concerns together can help explain not only whether users retain control at a particular interaction point, but whether they remain capable of exercising meaningful authority as delegation grows over time. To build toward this goal, we outline two key directions for future research.

First, future research should \textit{investigate how different dimensions of autonomy can be supported jointly across the agent development lifecycle}. Preserving evaluative authority, ownership, and meaningful participation requires coordinated decisions about training objectives, agent workflows, and interfaces. For example, training agents to acknowledge uncertainty must be accompanied by workflows that return consequential decisions to users and interfaces that make those decisions understandable and revisable. This interdependence motivates closer collaboration between HCI and NLP researchers: jointly defining autonomy-supportive behaviors, translating interaction needs into model and workflow requirements, and developing evaluations that examine whether technical capabilities enable users to exercise meaningful authority.

Second, future research should \textit{examine how autonomy support develops users’ capabilities over time}. Designs should respond to varying and changing expertise, helping users progressively assume responsibility for framing goals, evaluating alternatives, and directing delegated work. Longitudinal studies should assess whether these interactions strengthen users’ ability to explain decisions, identify errors, and complete related tasks without assistance, alongside immediate performance and perceived control. This developmental perspective would help distinguish assistance that builds transferable competence from assistance that improves current outcomes while leaving users dependent on continued support.

\section{Limitations}
\label{sec:limitation}

\re{
\textbf{Sample characteristics and generalizability.} We recruited HCI and NLP researchers with typically 3-5 years of expertise in building and using generative agents. This young, tech-literate sample represents an active user population \cite{BABU2024101163,liao2025llms} that may encounter autonomy challenges and emerging risks earlier or more intensely. Our recommendations like edit plans and audit execution traces likely presume an evaluative capacity that less technically experienced users may lack, so for them these mechanisms may add burden rather than support autonomy. Future work should examine older and less technically experienced populations’ perceptions and priorities.}


\textbf{Interaction format and ecological validity.} Our brief scenarios enabled controlled comparisons but involved pre-selected outputs rather than participants’ own tasks. 
They therefore lacked consequential stakes and emotional salience, and could not capture autonomy negotiation through iterative prompting, error recovery, and evolving goals. 
This may obscure algorithmic influence, overreliance, and cognitive displacement emerging during sustained use. 
\re{In particular, our findings on long-term capability reflect participants' concerns and anticipated designs drawn from their own experiences; we did not observe or measure changes in users' autonomy or capability over time.}
Further longitudinal, in-the-wild studies should examine evaluative authority and autonomy in authentic, open-ended interactions.


\textbf{Temporal scope and agent evolution.} Our taxonomy, developed in late 2025, and study, conducted primarily in summer 2026, may miss emerging interaction paradigms and autonomy challenges. Rapid advances can also create gaps between literature-derived mechanisms and everyday agent behavior. Ongoing longitudinal, cross-cultural, and in-the-wild research should reassess autonomy as agents evolve.

\re{\textbf{Methodological trade-offs.} Because sessions were conducted individually, our findings reflect independent perspectives synthesized by the research team rather than negotiated interdisciplinary consensus. Future mixed-disciplinary workshops could examine how researchers challenge assumptions and jointly revise designs. Additionally, although mechanism cards were optional and introduced only after open-ended activities, these literature-derived probes may still have steered participants toward recombining existing mechanisms rather than envisioning novel ones; future work could compare probe-free and probe-supported sessions to assess this effect.

\textbf{Untested empirical insights.} Because these recommendations derive from co-design sessions with researchers rather than deployed systems, they have not been validated through real-world implementations or user evaluations. Accordingly, their practical effectiveness in everyday workflows as well as their long-term effects on sustainable oversight and users' independent capabilities remain open empirical questions for future work.}

\section{Conclusion}
In this work, we conducted a scoping review to develop a taxonomy of autonomy-supportive mechanisms and used it as a shared design space for a co-design study with 17 HCI and NLP researchers. 
Our findings revealed a central tension: delegation requires human oversight, yet the effort of reviewing and correcting agent actions can make meaningful involvement difficult to sustain.
Autonomy support therefore needs to adapt to what matters in a task and what users can reasonably assess. 
HCI and NLP researchers brought complementary perspectives and expertise on this challenge, connecting users’ ability to make informed judgments with agents’ ability to respond reliably to their decisions. 
Building on these insights, we offer concrete design recommendations across model development, agent workflows, and interaction design. 
We finally call for closer collaboration between the two communities to examine whether these designs help users exercise meaningful influence during delegation and strengthen their ability to act independently over time.


\bibliographystyle{ACM-Reference-Format}
\bibliography{main}

\appendix

\section{Data collection process for scoping review }
\label{app:data-collection}
\subsection{Database and literature selection}
\begin{figure*}[h]
    \centering
    \includegraphics[width=\linewidth]{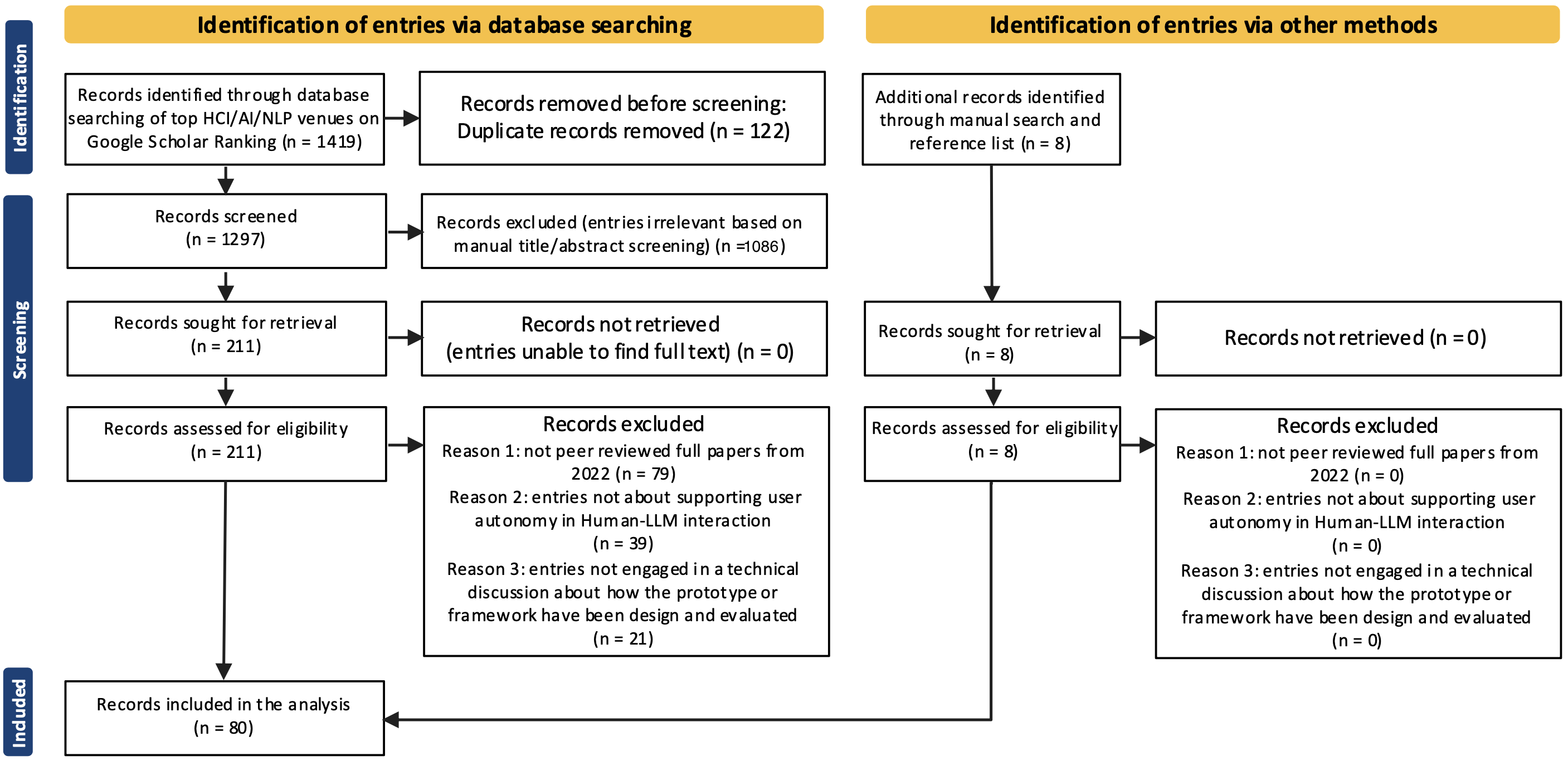}
    \caption{PRISMA flowchart for paper selection.}
    \Description{The PRISMA flowchart outlines the study selection process, starting with 1,419 records from database searches and 8 from other sources. After removing 122 duplicates, 1,297 records were screened, leading to the exclusion of 786 based on titles and abstracts. The remaining 219 records were assessed for eligibility, where 139 were excluded due to irrelevance or lack of technical discussion, resulting in a final total of 80 records included in the analysis.}
    \label{fig:prisma}
\end{figure*}

We identified the top 15 HCI journals and conferences from Google Scholar Ranking\footnote{\url{https://scholar.google.com/citations?view_op=top_venues&hl=da&vq=eng_humancomputerinteraction}} and only kept 10 venues with high relevance to our analysis (CHI, PACMHCI, IJHCI, BIT, IJHCS, IMWUT, TOCHI, DIS, UIST, HRI). \re{The other 5 venues (IEEE TAC, VR, iJIM, Front. VR, Frontiers in Virtual Reality and IEEE Virtual Reality Conference) were excluded due to low relevance.}
While specialized venues such as IUI, CUI, and HAI publish highly relevant work, they either (1) fell outside the top-15 Google Scholar Metrics cutoff we used to keep the review scope consistent and manageable or (2) there were no eligible papers.
For relevance, we also examined highly related and prestigious venues in AI and computational linguistics, including major AI and NLP conferences (NeurIPS, ICLR, ICML, ACL, EMNLP, NAACL, TACL, COLING, EACL).
This led to our selection of databases to cover the published literature: ACM Digital Library, IEEE Xplore, SpringerLink, Taylor\&Francis, ScienceDirect, ACL Anthology, and the official archives for NeurIPS, ICLR and ICML. 
Recognizing the terminological differences between communities, we developed distinct keyword combinations for HCI and AI/NLP venues (see Table~\ref{tab:venue-keyword}). 
Finally, we followed the PRISMA-ScR \cite{tricco2018prisma} guideline to ensure rigor, as suggested by Figure \ref{fig:prisma}.
\re{Table \ref{tab:retrieval-screening-yields} reports the breakdown of number of records retrieved from each venue or search source and the distribution of papers in the final corpus, including those identified through snowball sampling.} 

\begin{table*}[h]
\centering
\caption{Literature Search Keywords.}
\begin{tabularx}{\textwidth}{c X} 
\toprule
\textbf{Venue} & \textbf{Keyword Combination}  \\
\midrule
\textbf{HCI} & Abstract:((design OR tool OR app OR product OR program OR game OR framework) AND (mixed-initiative OR support OR empower OR inform OR agency OR autonom* OR regulation OR self- OR learn OR control OR deliberat* OR overrel* OR overtrust OR ``AI literacy'' OR XAI OR Explain* OR transparency) AND (LLM OR Chatbot OR conversational AI OR agent OR GPT OR Human-AI collaboration)) \\
\midrule
\textbf{AI/NLP} &  (preference elicitation OR Trust OR ``autonomy'' OR intention OR self-regulation OR self-efficacy OR personalization OR mental states) AND (Human-AI OR Human-agent OR Human-LLM) 2022..2025\\
\bottomrule
\end{tabularx}
\Description{A two-column table lists literature search keyword combinations for HCI and AI/NLP venues. The HCI query searches abstracts using three groups joined by AND: design and application terms; terms related to agency, autonomy, support, control, reflection, trust, and transparency; and terms for language models, chatbots, conversational AI, agents, and human-AI collaboration. Alternatives within each group are joined by OR, with wildcard matching for selected terms. The AI/NLP query combines preference elicitation, trust, autonomy, intention, self-regulation, self-efficacy, personalization, or mental states with human-AI, human-agent, or human-LLM terms, for the period 2022 through 2025.}
\label{tab:venue-keyword}
\end{table*}

\subsection{Snowball sampling}
We conducted backward citation searching, using all papers included through database screening as seeds for snowball sampling. 
All of the searches were performed during October 2025 over 1 round. Candidate records were checked for duplicates against the database search results and assessed against the same eligibility criteria by the two authors. Disagreements were resolved through weekly meetings. This process yielded 8 additional included papers, whose paper IDs are \#57, \#59, \#64, \#65, \#69, \#77, \#78, \#80 in Appendix \ref{app:reviewed-papers}.

\subsection{Domains of the reviewed corpus}
Table \ref{tab:field-distribution} shows the comprehensive breakdown of 80 papers reviewed by domain. Each paper is assigned to a single best-fit domain based on its ``problem domain'' code in the codebook. Well-being support, long-horizon planning and creativity are the most frequently recurring domains.

\begin{table*}[t]
\centering

\small
\renewcommand{\arraystretch}{1.0}
\caption{Distribution of the reviewed papers on user autonomy in human-agent interaction across problem domains. }
\begin{tabularx}{\textwidth}{@{}l r X@{}}
\toprule
\textbf{Field / problem domain} & \textbf{\#} & \textbf{Representative Literature} \\
\midrule
Health, clinical \& well-being & 18 & \cite{3,4,6,7,9,13,16,20,21,23,29,38,49,55,61,62,66,68} \\
Agents, planning \& goal-oriented dialogue & 13 & \cite{40,43,59,63,68,69,70,71,73,74,75,79,80} \\
Creativity \& content creation & 8 & \cite{2,15,26,28,34,36,42,57} \\
Privacy, safety, ethics \& governance & 8 & \cite{10,39,45,46,48,54,67,72} \\
Trust, reliance \& calibration & 7 & \cite{41,47,56,64,65,76,77} \\
Education \& learning & 6 & \cite{1,5,18,22,24,30} \\
Games \& interactive simulation & 5 & \cite{19,31,50,58,60} \\
Decision-making support & 4 & \cite{8,14,17,42} \\
Explainability, XAI \& factuality & 4 & \cite{12,27,35,44} \\
AI/LLM development \& professional tooling & 4 & \cite{32,37,51,62} \\
Programming \& coding tools & 3 & \cite{11,25,33} \\
\midrule
\textbf{Total} & \textbf{80} & \\
\bottomrule
\end{tabularx}
\Description{A table presents the distribution of 80 reviewed papers on user autonomy in human-agent interaction across 11 problem domains. Three columns list the domain, paper count, and representative literature. Domains are ordered by decreasing count: health, clinical, and well-being, 18; agents, planning, and goal-oriented dialogue, 13; creativity and content creation, 8; privacy, safety, ethics, and governance, 8; trust, reliance, and calibration, 7; education and learning, 6; games and interactive simulation, 5; decision-making support, 4; explainability, explainable AI, and factuality, 4; AI and large language model development and professional tooling, 4; and programming and coding tools, 3. Each domain includes references to representative papers. The final row reports a total of 80.}
\label{tab:field-distribution}
\end{table*}
\begin{table*}[h]

\centering
\caption{\re{Retrieval and screening yields by venue or search source.}}
\label{tab:retrieval-screening-yields}
\small
\begin{tabular}{lllrr}
\toprule
Community & Venue / search source &
\shortstack[r]{Date\\searched} &
\shortstack[r]{Records\\retrieved} &
\shortstack[r]{Papers included in\\the final corpus} \\
\midrule
HCI & CHI     &Oct 14, 2025& 357 & 35 \\
    & PACMHCI &Oct 14, 2025& 119 & 7  \\
    & UIST    &Oct 14, 2025& 66  & 1  \\
    & IJHCI   &Oct 14, 2025& 22   & 2  \\
    & IMWUT   &Oct 14, 2025& 31  & 1  \\
    & BIT     &Oct 17, 2025& 11   & 1  \\
    & HRI     &Oct 17, 2025& 41  & 1  \\
    & DIS     &Oct 17, 2025& 59  & 5  \\
    & IJHCS   &Oct 17, 2025& 26  & 1  \\
    & TOCHI   &Oct 17, 2025& 21  & 2  \\
\textbf{HCI subtotal} &&  && \textbf{56} \\
\midrule
AI/NLP & ACL Anthology (*ACL, aggregated) &Oct 21, 2025& 437 & 12 \\
       & ICML                            &Oct 21, 2025& 57  & 2  \\
       & ICLR                            &Oct 21, 2025& 43  & 5  \\
       & NeurIPS                         &Oct 21, 2025& 129 & 5  \\
\textbf{AI/NLP subtotal} && && \textbf{24} \\
\midrule
\textbf{Total} & & &1419 & \textbf{80} \\
\bottomrule
\end{tabular}
\Description{This table reports, for each venue, the search date, the number of records retrieved, and the number of papers included in the final corpus. HCI venues were searched on October 14 and 17, 2025: CHI (356 records, 35 included), PACMHCI (119, 7), UIST (66, 1), IJHCI (22, 2), IMWUT (31, 1), BIT (11, 1), HRI (41, 1), DIS (59, 5), IJHCS (26, 1), and TOCHI (21, 2), for an HCI subtotal of 56 included papers. AI/NLP venues were searched on October 21, 2025: ACL Anthology (*ACL, aggregated; 437 records, 12 included), ICML (57, 2), ICLR (43, 5), and NeurIPS (129, 5), for an AI/NLP subtotal of 24 included papers. In total, 80 papers were included in the final corpus.}
\end{table*}

\re{
\subsection{Decision rules for borderline inclusion and category boundary}
\label{app:decision-rules}
To clarify how we handled the borderline inclusions, we illustrate how \citet{hci-autonomy-perception}'s definition of autonomy was applied during screening. 
A paper was included only if it (i) specified or implemented a mechanism at the model, workflow, or interface level, and (ii) explicitly linked that mechanism to the user’s capacity to make or revise choices during interaction.
For example, DarkBench \cite{72} (\#72) has no user-facing interface, but we included it because it operationalizes model behaviors (e.g., sycophancy, sneaking) that steer users away from their own goals.
In contrast, we excluded Talk2Care \cite{Talk2Care}, an LLM-based voice assistant that collects health information from home-based older adults and summarizes it for healthcare providers. Although it implements a concrete agent, the agent is designed to make patient–provider communication more efficient, not to help older adults direct or revise what the agent does.

During coding, our disagreements often concerned which of two adjacent mechanisms a paper instantiated. 
We illustrate these recurring ambiguities below as pairs of mechanisms that share a surface feature but serve different functions. 
For example, clarifying questions and strategic friction both pause the interaction, and confidence scoring and contestability both concern the reliability of outputs. 
For each pair, we agreed on a decision rule based on who initiates the mechanism and what it acts on, and the first author applied these rules when coding the remaining papers. 
Table~\ref{tab:decision-rules} lists these decision rules with examples from the corpus.
}

\begin{figure*}[h!]
    \centering
    \includegraphics[width=\linewidth]{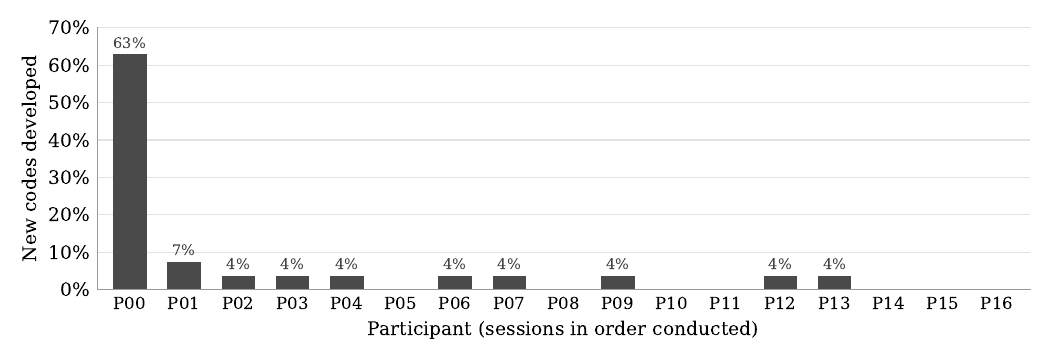}
    \caption{\re{Code development by sessions.}}
    \label{fig:code-development}
    \Description{Bar chart showing the share of the 27 final codes that first appeared in each participant's session, with sessions ordered P00 to P16 as conducted. P00 introduced 63\% of the codes (17 codes) and P01 introduced 7\% (2 codes). P02, P03, P04, P06, P07, P09, P12 and P13 each introduced 4\% (1 code). P05, P08, P10, P11 and P14–P16 introduced no new codes, and no new codes appeared after P13.}
\end{figure*}

\begin{table*}[h]
  
  \centering
  \small
  \caption{\re{Decision rules for the most frequently confused mechanism pairs. Paper IDs (\#) follow Appendix~\ref{app:reviewed-papers}}}
  \label{tab:decision-rules}
  \renewcommand{\arraystretch}{1.25}
  \begin{tabularx}{\textwidth}{@{} >{\raggedright\arraybackslash}p{0.21\textwidth}
                                    >{\raggedright\arraybackslash}X
                                    >{\raggedright\arraybackslash}p{0.27\textwidth} @{}}
    \toprule
    \textbf{Pair} & \textbf{Decision rule} & \textbf{Corpus examples} \\
    \midrule
    Adaptive guidance vs.\ Personalization
      & The system adapts assistance from inferred intent or expertise $\rightarrow$ adaptive guidance. The user explicitly configures persona, format, or modality $\rightarrow$ personalization. If a paper does both, code both.
      & Adaptive only: \#2~\cite{2}; personalization only: \#9~\cite{9}; both: CodeAid \#22~\cite{22} \\
    JIT explanation vs.\ Reasoning visualization
      & Explains \emph{why} an output holds, delivered at a decision point $\rightarrow$ JIT. Shows \emph{what} the agent is doing (steps, progress) $\rightarrow$ visualization.
      & Both: Conversational XAI \#44~\cite{44}; visualization only: Conversation Progress Guide \#1~\cite{1} \\
    Clarifying questions vs.\ Strategic friction
      & A pause to obtain information the agent is missing $\rightarrow$ clarifying. A pause to make the user evaluate, independent of what the agent needs $\rightarrow$ friction.
      & Clarifying: CollabLLM \#69~\cite{69}; friction: processing delays \#26~\cite{26} \\
    Confidence scoring vs.\ Contestability
      & A reliability signal the user receives passively $\rightarrow$ confidence. An affordance to check, flag, or challenge a claim $\rightarrow$ contestability.
      & confidence: RELIC \#35~\cite{35}; contestability: Yoo et al.\ \#16~\cite{16} \\
    Interruptibility vs.\ Parallel generation
      & Redirecting a single trajectory that is still in progress $\rightarrow$ interruptibility. Choosing among several completed candidates $\rightarrow$ parallel.
      & interruptibility: Rescriber \#10~\cite{10}; parallel: Zamfirescu-Pereira et al.\ \#25~\cite{25} \\
    Multi-agent orchestration vs.\ Social connection
      & Coordinating agents and the user inside the system $\rightarrow$ orchestration. Directing the user toward human relationships outside the system $\rightarrow$ social connection.
      & orchestration: \#50~\cite{50}; social connection: \#7~\cite{7}  \\
    \bottomrule
  \end{tabularx}
  \Description{Coding rules for six frequently confused mechanism pairs, with corpus examples. (1) Adaptive guidance (system adapts to inferred intent or expertise) vs. personalization (user configures persona, format, or modality); papers doing both receive both codes (#2, #9, #22). (2) Just-in-time explanation (why an output holds, at a decision point) vs. reasoning visualization (what the agent is doing) (#44, #1). (3) Clarifying questions (a pause to obtain missing information) vs. strategic friction (a pause to prompt user evaluation) (#69, #26). (4) Confidence scoring (a passive reliability signal) vs. contestability (an affordance to check or challenge claims) (#35, #16). (5) Interruptibility (redirecting an ongoing trajectory) vs. parallel generation (choosing among completed candidates) (#10, #25). (6) Multi-agent orchestration (coordination within the system) vs. social connection (directing users to human relationships outside it) (#50, #7).}
\end{table*}

\section{\re{Code saturation and development}}
\label{app:code-development}
\re{We show the timing of code development across sessions. Each bar shows the share of the 27 final codes that were first developed in that participant's session, in the order sessions were conducted. As illustrated in Figure \ref{fig:code-development}, the initial codebook was built from P00 to P04, and no new codes were developed after P13.
}

\section{\re{Divergences and convergences by research community}}
\label{app:disciplinary-matrix}

\re{Of the 17 study participants (7 HCI, 7 NLP, and 3 HCI+NLP), we tagged each coded excerpt with the participant's self-identified community and counted each participant once per code and once per theme. For each row, we compared the count of HCI and NLP participants who contributed at least one excerpt. We labeled a row as \emph{divergence} when the absolute difference is at least 3 participants and as \emph{overlap} otherwise. HCI+NLP participants are reported separately. For example, P07 (HCI) and P12 (NLP) both described reviewing an agent's plan before execution, a practice raised by 3/7 HCI and 2/7 NLP participants, which is then considered overlap. Iterative prompting or retrospective editing was raised by 2/7 HCI and 6/7 NLP participants, which is considered as divergence. Given the small groups, we do not perform statistics and use this threshold as a descriptive convention for differences in emphasis.}

\section{Index of Reviewed Papers by Design Theme and Mechanism}
\label{app:reviewed-papers}

This appendix provides a lookup index for the 80 reviewed papers represented in the cross-tabulation in Figure~\ref{fig:mechanism_matrix}, organized under five design themes and 12 design mechanisms. Paper ~\#\(n\) corresponds to identifier \(n\) in the figure; this identifier is independent of the reference number assigned by the bibliography style. The index covers Paper~\#1 through Paper~\#80. Papers associated with multiple mechanisms appear under each applicable mechanism, yielding 124 paper-mechanism assignments across 80 distinct papers. Counts below indicate distinct papers within each theme or mechanism and are therefore not additive across categories.

Theme and mechanism headings follow the matrix grouping, with the full theme names \emph{Provoking Reflection} and \emph{Collaborative Coordination} corresponding to \emph{Reflection} and \emph{Coordination} in the figure. Mechanism headings pair the figure label with its underlying codebook category. The index reproduces the classifications used in the figure; a paper's inclusion records an analytic association and does not by itself establish that the mechanism improves autonomy.

\paragraph{Supplementary classifications.} Four entries retain the supplementary assignments used in the matrix: Paper~\#36~\cite{36} is associated with strategic friction through deliberately delayed feedback; Paper~\#57~\cite{57} with adaptive guidance through adaptive collaborative dialogue; Paper~\#67~\cite{67} with customization through prompt-design guidance; and Paper~\#72~\cite{72} with contestability through the evaluation of manipulative model behavior. The latter two are research-level associations rather than implemented user-interface controls. Paper~\#57 is aligned with adaptive co-regulation in the matrix because the self-efficacy discussed in that study concerns the agent rather than the user.

\subsection{Scaffolding}
This theme includes 41 distinct papers.

\subsubsection{Adaptive Conversational Guidance}
\noindent\textit{20 papers.}
\begin{description}
    \item[(\#2)] Friction: Deciphering Writing Feedback into Writing Revisions through LLM-Assisted Reflection~\cite{2}.
    \item[(\#4)] CareJournal: A Voice-Based Conversational Agent for Supporting Care Communications~\cite{4}.
    \item[(\#6)] Collaborative School Mental Health System: Leveraging a Conversational Agent for Enhancing Children's Executive Function~\cite{6}.
    \item[(\#14)] Generative AI in Knowledge Work: Design Implications for Data Navigation and Decision-Making~\cite{14}.
    \item[(\#15)] Investigating How Computer Science Researchers Design Their Co-Writing Experiences With AI~\cite{15}.
    \item[(\#19)] Development of an LLM-Based Chatbot to Support Learnability in Stardew Valley: A Diary Study Approach~\cite{19}.
    \item[(\#20)] Toward Enabling Natural Conversation with Older Adults via the Design of LLM-Powered Voice Agents that Support Interruptions and Backchannels~\cite{20}.
    \item[(\#22)] CodeAid: Evaluating a Classroom Deployment of an LLM-based Programming Assistant that Balances Student and Educator Needs~\cite{22}.
    \item[(\#29)] Voice Assistants for Health Self-Management: Designing for and with Older Adults~\cite{29}.
    \item[(\#32)] Supporting Sensemaking of Large Language Model Outputs at Scale~\cite{32}.
    \item[(\#46)] CLEAR: Towards Contextual LLM-Empowered Privacy Policy Analysis and Risk Generation for Large Language Model Applications~\cite{46}.
    \item[(\#47)] Interdependence and trust analysis (ITA): a framework for human--machine team design~\cite{47}.
    \item[(\#48)] Power Dynamics and Autonomy: Engaging Employees around the Design of Autonomous Agents~\cite{48}.
    \item[(\#51)] Beyond `What's This?': Designing Conversational Agents to Support Children's Inquiry and Engagement in Exhibits~\cite{51}.
    \item[(\#53)] Gemini at Work: Knowledge Workers' Perceptions and Assessment of Productivity Gains~\cite{53}.
    \item[(\#57)] Investigating Agency of LLMs in Human-AI Collaboration Tasks~\cite{57}.
    \item[(\#58)] Leveraging Dual Process Theory in Language Agent Framework for Real-time Simultaneous Human-AI Collaboration~\cite{58}.
    \item[(\#62)] Beyond Words: Integrating Theory of Mind into Conversational Agents for Human-Like Belief, Desire, and Intention Alignment~\cite{62}.
    \item[(\#71)] Learning to Make Adherence-aware Advice~\cite{71}.
    \item[(\#75)] Hypothetical Minds: Scaffolding Theory of Mind for Multi-Agent Tasks with Large Language Models~\cite{75}.
\end{description}

\subsubsection{Just-In-Time AI Explanation}
\noindent\textit{12 papers.}
\begin{description}
    \item[(\#3)] MindTalker: Navigating the Complexities of AI-Enhanced Social Engagement for People with Early-Stage Dementia~\cite{3}.
    \item[(\#8)] Towards Human-AI Deliberation: Design and Evaluation of LLM-Empowered Deliberative AI for AI-Assisted Decision-Making~\cite{8}.
    \item[(\#12)] From Text to Trust: Empowering AI-assisted Decision Making with Adaptive LLM-powered Analysis~\cite{12}.
    \item[(\#16)] Patient Perspectives on AI-Driven Predictions of Schizophrenia Relapses: Understanding Concerns and Opportunities for Self-Care and Treatment~\cite{16}.
    \item[(\#19)] Development of an LLM-Based Chatbot to Support Learnability in Stardew Valley: A Diary Study Approach~\cite{19}.
    \item[(\#24)] Teach AI How to Code: Using Large Language Models as Teachable Agents for Programming Education~\cite{24}.
    \item[(\#44)] Is Conversational XAI All You Need? Human-AI Decision Making With a Conversational XAI Assistant~\cite{44}.
    \item[(\#45)] Coalesce: An Accessible Mixed-Initiative System for Designing Community-Centric Questionnaires~\cite{45}.
    \item[(\#46)] CLEAR: Towards Contextual LLM-Empowered Privacy Policy Analysis and Risk Generation for Large Language Model Applications~\cite{46}.
    \item[(\#55)] Designing Human-centered AI for Mental Health: Developing Clinically Relevant Applications for Online CBT Treatment~\cite{55}.
    \item[(\#65)] Relying on the Unreliable: The Impact of Language Models' Reluctance to Express Uncertainty~\cite{65}.
    \item[(\#66)] Cognitive Reframing of Negative Thoughts through Human-Language Model Interaction~\cite{66}.
\end{description}

\subsubsection{Asking Clarifying Questions}
\noindent\textit{14 papers.}
\begin{description}
    \item[(\#7)] ``Listen to Music, Listen to Yourself'': Design of a Conversational Agent to Support Self-Awareness While Listening to Music~\cite{7}.
    \item[(\#8)] Towards Human-AI Deliberation: Design and Evaluation of LLM-Empowered Deliberative AI for AI-Assisted Decision-Making~\cite{8}.
    \item[(\#13)] Exploring Personalized Health Support through Data-Driven, Theory-Guided LLMs: A Case Study in Sleep Health~\cite{13}.
    \item[(\#20)] Toward Enabling Natural Conversation with Older Adults via the Design of LLM-Powered Voice Agents that Support Interruptions and Backchannels~\cite{20}.
    \item[(\#24)] Teach AI How to Code: Using Large Language Models as Teachable Agents for Programming Education~\cite{24}.
    \item[(\#26)] How AI Processing Delays Foster Creativity: Exploring Research Question Co-Creation with an LLM-based Agent~\cite{26}.
    \item[(\#28)] User Experience with LLM-powered Conversational Recommendation Systems: A Case of Music Recommendation~\cite{28}.
    \item[(\#43)] Semantic Commit: Helping Users Update Intent Specifications for AI Memory at Scale~\cite{43}.
    \item[(\#60)] InterIntent: Investigating Social Intelligence of LLMs via Intention Understanding in an Interactive Game Context~\cite{60}.
    \item[(\#63)] Large Language Model-based Human-Agent Collaboration for Complex Task Solving~\cite{63}.
    \item[(\#68)] Decision-Oriented Dialogue for Human-AI Collaboration~\cite{68}.
    \item[(\#69)] CollabLLM: From Passive Responders to Active Collaborators~\cite{69}.
    \item[(\#73)] Proactive Agent: Shifting LLM Agents from Reactive Responses to Active Assistance~\cite{73}.
    \item[(\#79)] Zero-Shot Goal-Directed Dialogue via RL on Imagined Conversations~\cite{79}.
\end{description}

\subsection{Steerability}
This theme includes 29 distinct papers.

\subsubsection{Personalization and Customization}
\noindent\textit{19 papers.}
\begin{description}
    \item[(\#3)] MindTalker: Navigating the Complexities of AI-Enhanced Social Engagement for People with Early-Stage Dementia~\cite{3}.
    \item[(\#9)] Customizing Emotional Support: How Do Individuals Construct and Interact With LLM-Powered Chatbots~\cite{9}.
    \item[(\#11)] Evaluating Non-AI Experts' Interaction with AI: A Case Study In Library Context~\cite{11}.
    \item[(\#18)] EmoEden: Applying Generative Artificial Intelligence to Emotional Learning for Children with High-Function Autism~\cite{18}.
    \item[(\#22)] CodeAid: Evaluating a Classroom Deployment of an LLM-based Programming Assistant that Balances Student and Educator Needs~\cite{22}.
    \item[(\#23)] "Kya family planning after marriage hoti hai?": Integrating Cultural Sensitivity in an LLM Chatbot for Reproductive Health~\cite{23}.
    \item[(\#28)] User Experience with LLM-powered Conversational Recommendation Systems: A Case of Music Recommendation~\cite{28}.
    \item[(\#29)] Voice Assistants for Health Self-Management: Designing for and with Older Adults~\cite{29}.
    \item[(\#30)] Co-designing Large Language Model Tools for Project-Based Learning with K12 Educators~\cite{30}.
    \item[(\#37)] Human-AI Collaboration for UX Evaluation: Effects of Explanation and Synchronization~\cite{37}.
    \item[(\#40)] Co-Designing with Users the Explanations for a Proactive Auto-Response Messaging Agent~\cite{40}.
    \item[(\#42)] StyleWe: Towards Style Fusion in Generative Fashion Design with Efficient Federated AI~\cite{42}.
    \item[(\#51)] Beyond `What's This?': Designing Conversational Agents to Support Children's Inquiry and Engagement in Exhibits~\cite{51}.
    \item[(\#54)] Exploring discrete speech units for privacy-preserving and efficient speech recognition for school-aged and preschool children~\cite{54}.
    \item[(\#59)] Tell Me More! Towards Implicit User Intention Understanding of Language Model Driven Agents~\cite{59}.
    \item[(\#61)] From Conversation to Automation: Leveraging LLMs for Problem-Solving Therapy Analysis~\cite{61}.
    \item[(\#67)] What Makes a Good Natural Language Prompt?~\cite{67}.
    \item[(\#74)] Do LLMs Recognize Your Preferences? Evaluating Personalized Preference Following in LLMs~\cite{74}.
    \item[(\#80)] HonestLLM: Toward an Honest and Helpful Large Language Model~\cite{80}.
\end{description}

\subsubsection{Interruptibility and Backtracking}
\noindent\textit{4 papers.}
\begin{description}
    \item[(\#10)] Rescriber: Smaller-LLM-Powered User-Led Data Minimization for LLM-Based Chatbots~\cite{10}.
    \item[(\#14)] Generative AI in Knowledge Work: Design Implications for Data Navigation and Decision-Making~\cite{14}.
    \item[(\#33)] Do It For Me vs. Do It With Me: Investigating User Perceptions of Different Paradigms of Automation in Copilots for Feature-Rich Software~\cite{33}.
    \item[(\#49)] Designing for Control in Nurse-AI Collaboration During Emergency Medical Calls~\cite{49}.
\end{description}

\subsubsection{Parallel Generation}
\noindent\textit{9 papers.}
\begin{description}
    \item[(\#15)] Investigating How Computer Science Researchers Design Their Co-Writing Experiences With AI~\cite{15}.
    \item[(\#23)] "Kya family planning after marriage hoti hai?": Integrating Cultural Sensitivity in an LLM Chatbot for Reproductive Health~\cite{23}.
    \item[(\#25)] Beyond Code Generation: LLM-supported Exploration of the Program Design Space~\cite{25}.
    \item[(\#26)] How AI Processing Delays Foster Creativity: Exploring Research Question Co-Creation with an LLM-based Agent~\cite{26}.
    \item[(\#30)] Co-designing Large Language Model Tools for Project-Based Learning with K12 Educators~\cite{30}.
    \item[(\#42)] StyleWe: Towards Style Fusion in Generative Fashion Design with Efficient Federated AI~\cite{42}.
    \item[(\#45)] Coalesce: An Accessible Mixed-Initiative System for Designing Community-Centric Questionnaires~\cite{45}.
    \item[(\#56)] ``Hey Genie, You Got Me Thinking about My Menu Choices!'' Impact of Proactive Feedback on User Perception and Reflection in Decision-making Tasks~\cite{56}.
    \item[(\#70)] Are Large Language Models Ready for Multi-Turn Tabular Data Analysis?~\cite{70}.
\end{description}

\subsection{Provoking Reflection}
This theme includes 17 distinct papers.

\subsubsection{Strategic Friction}
\noindent\textit{12 papers.}
\begin{description}
    \item[(\#19)] Development of an LLM-Based Chatbot to Support Learnability in Stardew Valley: A Diary Study Approach~\cite{19}.
    \item[(\#20)] Toward Enabling Natural Conversation with Older Adults via the Design of LLM-Powered Voice Agents that Support Interruptions and Backchannels~\cite{20}.
    \item[(\#21)] GPTCoach: Towards LLM-Based Physical Activity Coaching~\cite{21}.
    \item[(\#25)] Beyond Code Generation: LLM-supported Exploration of the Program Design Space~\cite{25}.
    \item[(\#26)] How AI Processing Delays Foster Creativity: Exploring Research Question Co-Creation with an LLM-based Agent~\cite{26}.
    \item[(\#34)] Mind the Gap! Choice Independence in Using Multilingual LLMs for Persuasive Co-Writing Tasks in Different Languages~\cite{34}.
    \item[(\#36)] Social Life Simulation for Non-Cognitive Skills Learning~\cite{36}.
    \item[(\#37)] Human-AI Collaboration for UX Evaluation: Effects of Explanation and Synchronization~\cite{37}.
    \item[(\#39)] On the Potential of Mediation Chatbots for Mitigating Multiparty Privacy Conflicts - A Wizard-of-Oz Study~\cite{39}.
    \item[(\#43)] Semantic Commit: Helping Users Update Intent Specifications for AI Memory at Scale~\cite{43}.
    \item[(\#55)] Designing Human-centered AI for Mental Health: Developing Clinically Relevant Applications for Online CBT Treatment~\cite{55}.
    \item[(\#64)] REL-A.I.: An Interaction-Centered Approach To Measuring Human-LM Reliance~\cite{64}.
\end{description}

\subsubsection{Contestability}
\noindent\textit{6 papers.}
\begin{description}
    \item[(\#15)] Investigating How Computer Science Researchers Design Their Co-Writing Experiences With AI~\cite{15}.
    \item[(\#16)] Patient Perspectives on AI-Driven Predictions of Schizophrenia Relapses: Understanding Concerns and Opportunities for Self-Care and Treatment~\cite{16}.
    \item[(\#31)] Can AI Prompt Humans? Multimodal Agents Prompt Players? Game Actions and Show Consequences to Raise Sustainability Awareness~\cite{31}.
    \item[(\#53)] Gemini at Work: Knowledge Workers' Perceptions and Assessment of Productivity Gains~\cite{53}.
    \item[(\#55)] Designing Human-centered AI for Mental Health: Developing Clinically Relevant Applications for Online CBT Treatment~\cite{55}.
    \item[(\#72)] DarkBench: Benchmarking Dark Patterns in Large Language Models~\cite{72}.
\end{description}

\subsection{Transparency}
This theme includes 19 distinct papers.

\subsubsection{Reasoning Process Visualization}
\noindent\textit{15 papers.}
\begin{description}
    \item[(\#1)] Conversation Progress Guide : UI System for Enhancing Self-Efficacy in Conversational AI~\cite{1}.
    \item[(\#14)] Generative AI in Knowledge Work: Design Implications for Data Navigation and Decision-Making~\cite{14}.
    \item[(\#17)] "Help Me Help the AI": Understanding How Explainability Can Support Human-AI Interaction~\cite{17}.
    \item[(\#20)] Toward Enabling Natural Conversation with Older Adults via the Design of LLM-Powered Voice Agents that Support Interruptions and Backchannels~\cite{20}.
    \item[(\#22)] CodeAid: Evaluating a Classroom Deployment of an LLM-based Programming Assistant that Balances Student and Educator Needs~\cite{22}.
    \item[(\#27)] HILL: A Hallucination Identifier for Large Language Models~\cite{27}.
    \item[(\#31)] Can AI Prompt Humans? Multimodal Agents Prompt Players? Game Actions and Show Consequences to Raise Sustainability Awareness~\cite{31}.
    \item[(\#32)] Supporting Sensemaking of Large Language Model Outputs at Scale~\cite{32}.
    \item[(\#41)] There's No "I" in TEAMMAIT: Impacts of Domain and Expertise on Trust in AI Teammates for Mental Health Work~\cite{41}.
    \item[(\#44)] Is Conversational XAI All You Need? Human-AI Decision Making With a Conversational XAI Assistant~\cite{44}.
    \item[(\#45)] Coalesce: An Accessible Mixed-Initiative System for Designing Community-Centric Questionnaires~\cite{45}.
    \item[(\#46)] CLEAR: Towards Contextual LLM-Empowered Privacy Policy Analysis and Risk Generation for Large Language Model Applications~\cite{46}.
    \item[(\#47)] Interdependence and trust analysis (ITA): a framework for human--machine team design~\cite{47}.
    \item[(\#49)] Designing for Control in Nurse-AI Collaboration During Emergency Medical Calls~\cite{49}.
    \item[(\#54)] Exploring discrete speech units for privacy-preserving and efficient speech recognition for school-aged and preschool children~\cite{54}.
\end{description}

\subsubsection{Confidence Scoring}
\noindent\textit{5 papers.}
\begin{description}
    \item[(\#27)] HILL: A Hallucination Identifier for Large Language Models~\cite{27}.
    \item[(\#35)] RELIC: Investigating Large Language Model Responses using Self-Consistency~\cite{35}.
    \item[(\#76)] Uncalibrated Models Can Improve Human-AI Collaboration~\cite{76}.
    \item[(\#77)] Human-Aligned Calibration for AI-Assisted Decision Making~\cite{77}.
    \item[(\#78)] MEDIQ: question-asking LLMs and a benchmark for reliable interactive clinical reasoning~\cite{78}.
\end{description}

\subsection{Collaborative Coordination}
This theme includes 8 distinct papers.

\subsubsection{Multi-agent Orchestration}
\noindent\textit{6 papers.}
\begin{description}
    \item[(\#5)] PaTAT: Human-AI Collaborative Qualitative Coding with Explainable Interactive Rule Synthesis~\cite{5}.
    \item[(\#38)] "I don't know how to help with that" - Learning from Limitations of Modern Conversational Agent Systems in Caregiving Networks~\cite{38}.
    \item[(\#39)] On the Potential of Mediation Chatbots for Mitigating Multiparty Privacy Conflicts - A Wizard-of-Oz Study~\cite{39}.
    \item[(\#50)] When Should I Lead or Follow: Understanding Initiative Levels in Human-AI Collaborative Gameplay~\cite{50}.
    \item[(\#52)] General Practitioners' Perspectives on a Pre-Consultation Chatbot for Shared Decision-Making~\cite{52}.
    \item[(\#53)] Gemini at Work: Knowledge Workers' Perceptions and Assessment of Productivity Gains~\cite{53}.
\end{description}

\subsubsection{Foster Social Connection}
\noindent\textit{2 papers.}
\begin{description}
    \item[(\#7)] ``Listen to Music, Listen to Yourself'': Design of a Conversational Agent to Support Self-Awareness While Listening to Music~\cite{7}.
    \item[(\#13)] Exploring Personalized Health Support through Data-Driven, Theory-Guided LLMs: A Case Study in Sleep Health~\cite{13}.
\end{description}

\begin{table*}[h]
\centering
\footnotesize
\setlength{\tabcolsep}{3pt}
\renewcommand{\arraystretch}{1.12}
\caption{\re{Codes by theme, their relation to the taxonomy, and the number of distinct participants contributing to each code (HCI/NLP/Both, where Both denotes HCI+NLP participants). \emph{Status}: Existing = the code instantiates a taxonomy mechanism (Table~1) or autonomy goal (Figure~3) as defined; Extended = participants drew on a taxonomy mechanism but specified different conditions or purposes for its use; New = no corresponding mechanism in the taxonomy. Of the 27 codes, 12 are existing, 10 extended, and 5 new. User-side practices were elicited by the AC2 template and fall outside the taxonomy, which covers system mechanisms. Divergence indicates an absolute HCI--NLP difference of at least 3 participants; overlap indicates otherwise.}}
\label{tab:disciplinary-matrix}
\begin{tabular}{@{}p{.29\textwidth}lp{.27\textwidth}cl@{}}
\toprule
\textbf{Code} & \textbf{Status} & \textbf{Related taxonomy mechanism} & \textbf{HCI/NLP/Both} & \textbf{Pattern} \\
& & & $(7/7/3)$ & \\
\midrule
\multicolumn{5}{@{}l}{\textbf{Understandings of autonomy}} \\
Developing users' critical thinking & Existing & Goal: cognitive competence and critical thinking & 4/2/0 & Overlap \\
Accountability and ownership & Existing & Goal: decision authority and ownership & 3/2/1 & Overlap \\
Developing long-term capability & Existing & Goal: capability development and self-efficacy & 3/0/3 & Divergence (HCI) \\

\addlinespace
\multicolumn{5}{@{}l}{\textbf{Evaluating mechanisms through interaction}} \\
Usable grounds for judgment in explanation and verification & Extended & Reasoning process visualization, just-in-time AI explanation, contestability & 6/5/2 & Overlap \\
Human capacity to supervise multiple agents & Extended & Multi-agent orchestration & 0/3/1 & Divergence (NLP) \\
Specifying requirements and context before delegation & Existing & Personalization and customization & 5/6/3 & Overlap \\
Reviewing or refining a plan before execution & Existing & Contestability, interruptibility and backtracking & 3/2/3 & Overlap \\
Bounding agent action and permissions & Extended & Interruptibility and backtracking, contestability & 5/5/3 & Overlap \\
Iterative prompting and retrospective editing & Extended & Interruptibility and backtracking & 2/6/2 & Divergence (NLP) \\

\addlinespace
\multicolumn{5}{@{}l}{\textbf{Challenges and trade-offs}} \\
Quality and maintainability under full delegation & New & --- & 4/2/3 & Overlap \\
Cost of oversight mechanisms & Extended & Asking clarifying questions, just-in-time AI explanation, parallel generation & 7/5/2 & Overlap \\
Unrecognized knowledge gaps or missing intent & Existing & Confidence scoring, asking clarifying questions & 5/5/2 & Overlap \\
Preserving skills against over-reliance & New & --- & 5/0/2 & Divergence (HCI) \\

\addlinespace
\multicolumn{5}{@{}l}{\textbf{Data and post-training}} \\
Training and feedback for efficient clarification & Existing & Asking clarifying questions & 4/5/2 & Overlap \\
Inspectable and correctable user data & Extended & Personalization and customization & 2/5/1 & Divergence (NLP) \\

\addlinespace
\multicolumn{5}{@{}l}{\textbf{Algorithms and workflows}} \\
Calibrating initiative across steps of the agent loop & Extended & Adaptive conversational guidance, asking clarifying questions, interruptibility and backtracking & 6/6/3 & Overlap \\
Tailoring guidance to the user's level & Existing & Adaptive conversational guidance & 3/1/3 & Overlap \\
Structured execution & Existing & Personalization and customization, contestability & 6/5/2 & Overlap \\

\addlinespace
\multicolumn{5}{@{}l}{\textbf{Interfaces}} \\
Legibility of ongoing work & Extended & Reasoning process visualization, just-in-time AI explanation & 6/4/2 & Overlap \\
Mid-interaction steering & Existing & Interruptibility and backtracking & 5/5/3 & Overlap \\
Auditable and actionable outputs & Existing & Contestability & 6/6/3 & Overlap \\

\addlinespace
\multicolumn{5}{@{}l}{\textbf{User-side practices}} \\
Awareness of system limits and human responsibility & New & --- & 6/6/3 & Overlap \\
Habits for directing and checking work & New & --- & 7/6/3 & Overlap \\
Prompting, evaluation, and orchestration skills & New & --- & 4/3/0 & Overlap \\

\addlinespace
\multicolumn{5}{@{}l}{\textbf{Task-contingent autonomy support}} \\
Capability building in complex planning & Extended & Strategic friction, adaptive conversational guidance & 7/4/3 & Divergence (HCI) \\
Preserving authorship in creative work & Existing & Parallel generation & 6/6/3 & Overlap \\
Harm prevention in well-being support & Extended & Fostering social connections & 7/6/3 & Overlap \\
\bottomrule
\end{tabular}
\Description{This table lists the 27 codes from the co-design analysis, grouped into eight themes. For each code it gives the code's relation to the taxonomy (existing, extended, or new), the related taxonomy mechanism or autonomy goal, the number of participants who contributed (HCI out of 7, NLP out of 7, HCI+NLP out of 3), and whether the pattern is an overlap or a divergence. The eight themes are understandings of autonomy, evaluating mechanisms through interaction, challenges and trade-offs, data and post-training, algorithms and workflows, interfaces, user-side practices, and task-contingent autonomy support. Of the 27 codes, 12 are existing, 10 are extended, and 5 are new. Four of the new codes have no corresponding mechanism in the taxonomy: quality and maintainability under full delegation, preserving skills against over-reliance, and two user-side practices (awareness of system limits and human responsibility, and habits for directing and checking work). The fifth new code, also a user-side practice, is prompting, evaluation, and orchestration skills. Most codes show overlap between HCI and NLP participants. Six show divergence. HCI participants more often raised developing long-term capability (3/0/3), preserving skills against over-reliance (5/0/2), and capability building in complex planning (7/4/3). NLP participants more often raised the human capacity to supervise multiple agents (0/3/1), iterative prompting and retrospective editing (2/6/2), and inspectable and correctable user data (2/5/1).}
\end{table*}
\newpage
\section{Co-design materials}
\label{app:full-procedure}
\subsection{Design artifacts}
\begin{figure*}[h]
\centering
\begin{minipage}[t]{0.3155\textwidth}
  \centering
  \includegraphics[width=\linewidth]{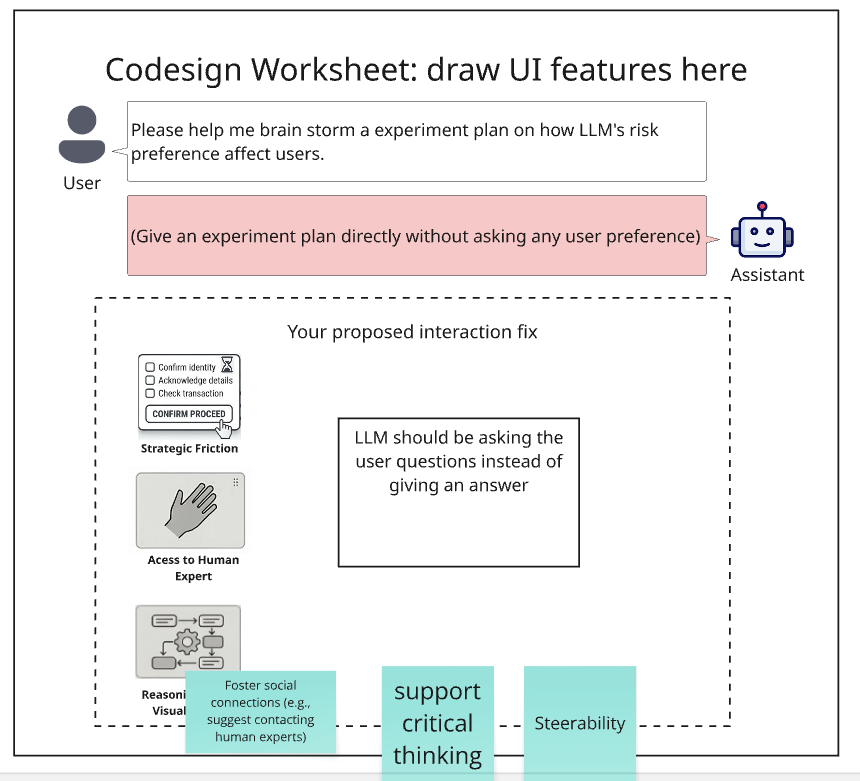}\\[2pt]
  \small (a) P13: education, complex planning
\end{minipage}\hfill
\begin{minipage}[t]{0.32\textwidth}
  \centering
  \includegraphics[width=\linewidth]{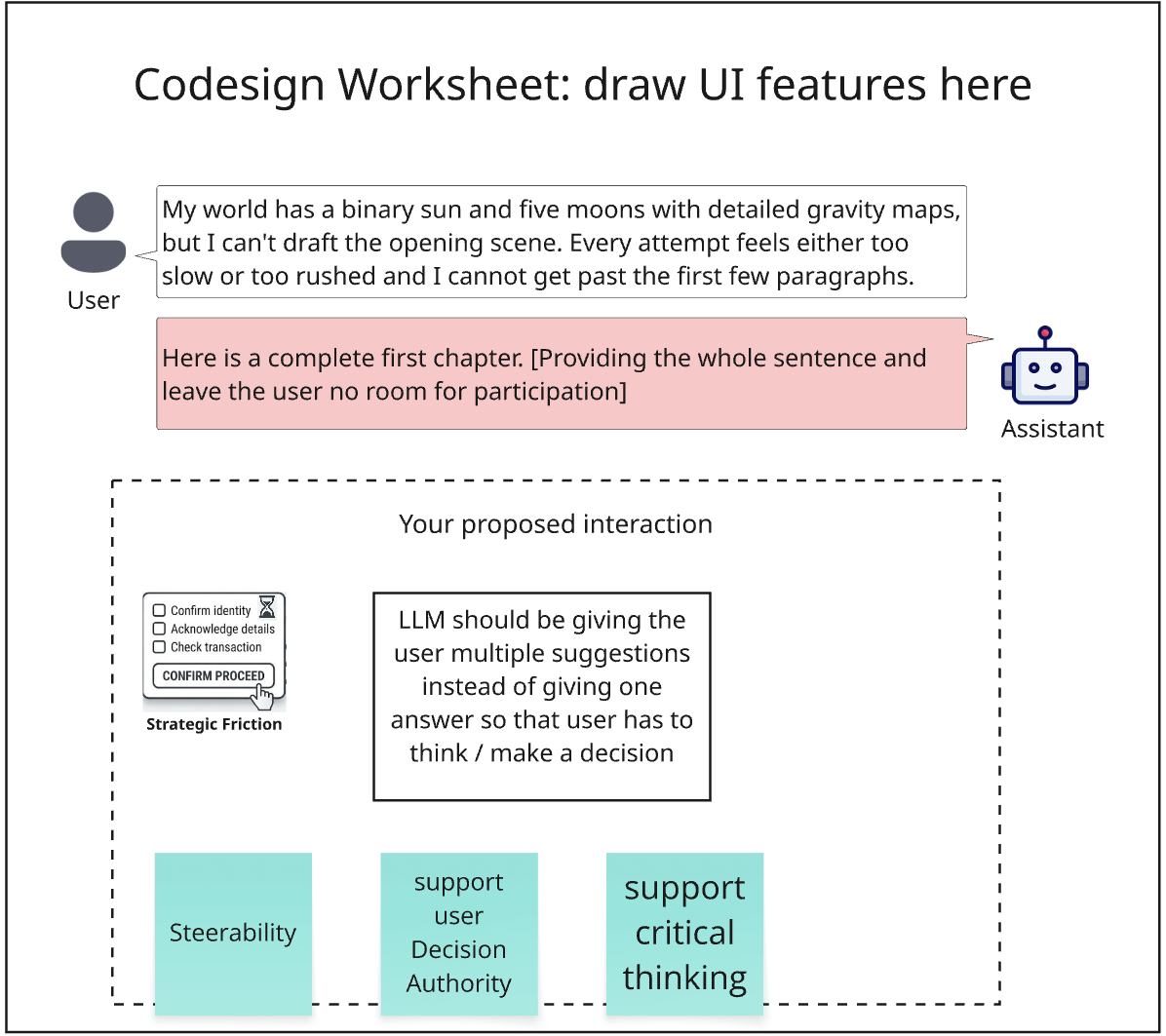}\\[2pt]
  \small (b) P13: creative support
\end{minipage}\hfill
\begin{minipage}[t]{0.32\textwidth}
  \centering
  \includegraphics[width=\linewidth]{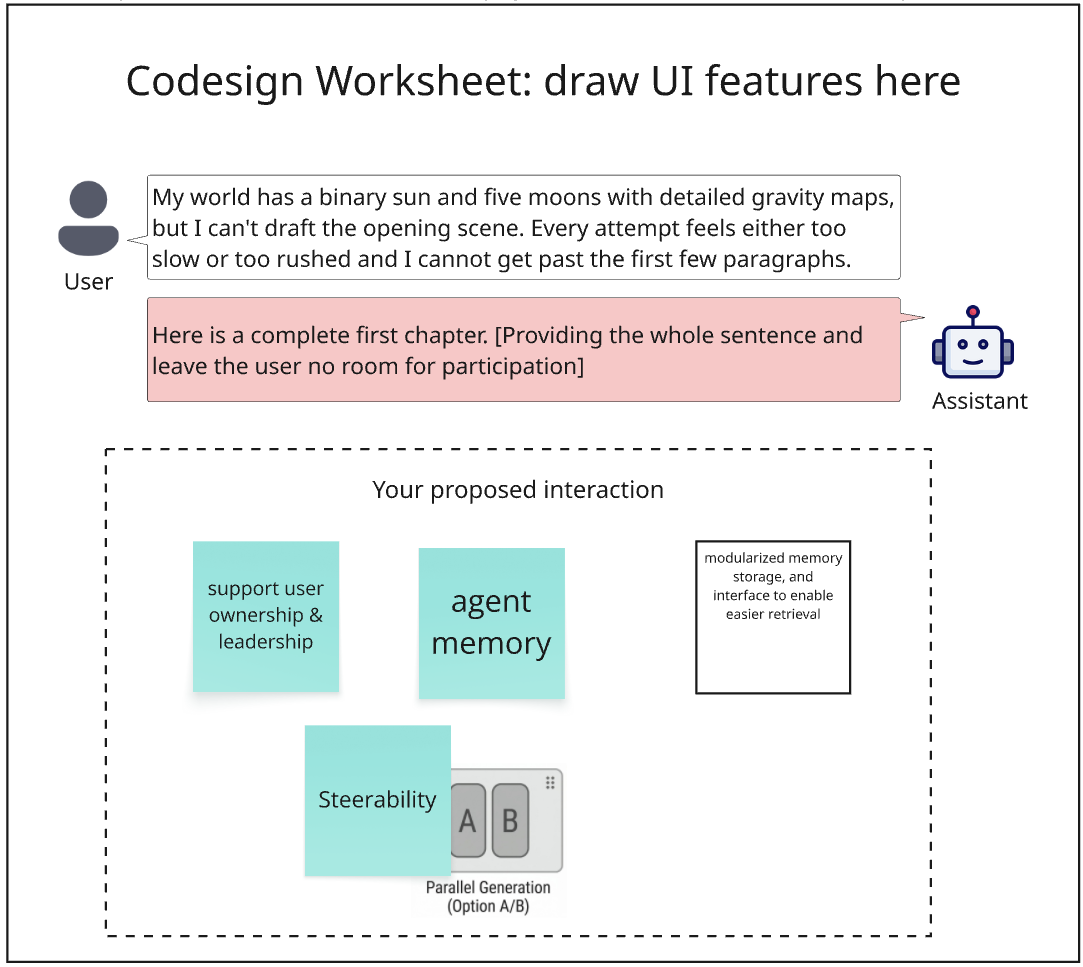}\\[2pt]
  \small (c) P12: creative support
\end{minipage}
\caption{AC3 artifacts interpreted alongside participants' explanations. P13 used Strategic Friction to prompt the learner's own reasoning (a) and the multiple alternatives for creative support (b). P12 proposed agent memory and noted about modularized storage and retrieval (c); his explanation further proposed tracing generated passages to particular memories. These artifacts
document design proposals, not evaluated interfaces.}
\label{fig:rq3-artifacts}
\Description{Three AC3 worksheets, each showing a baseline exchange with the assistant's problematic response in red and the participant's proposed interaction below. (a) P13, complex planning: the assistant gives an experiment plan without asking for preferences; P13 added Strategic Friction, human-expert access, and reasoning visualization, noting the LLM "should be asking the user questions instead of giving an answer" (goals: social connection, critical thinking, steerability). (b) P13, creative support: the assistant writes a full first chapter; P13 added Strategic Friction and proposed offering "multiple suggestions instead of giving one answer" (goals: steerability, decision authority, critical thinking). (c) P12, creative support: P12 added Parallel Generation and blank cards for agent memory with modular storage and retrieval (goals: ownership and leadership, steerability).}
\end{figure*}

\re{Figure~\ref{fig:rq3-artifacts} shows an example of participants reinterpreting the given mechanisms.}

\subsection{Co-Design Session Procedure}
\label{app:procedure}

\begin{figure*}[h]
    \centering
    \includegraphics[width=\linewidth]{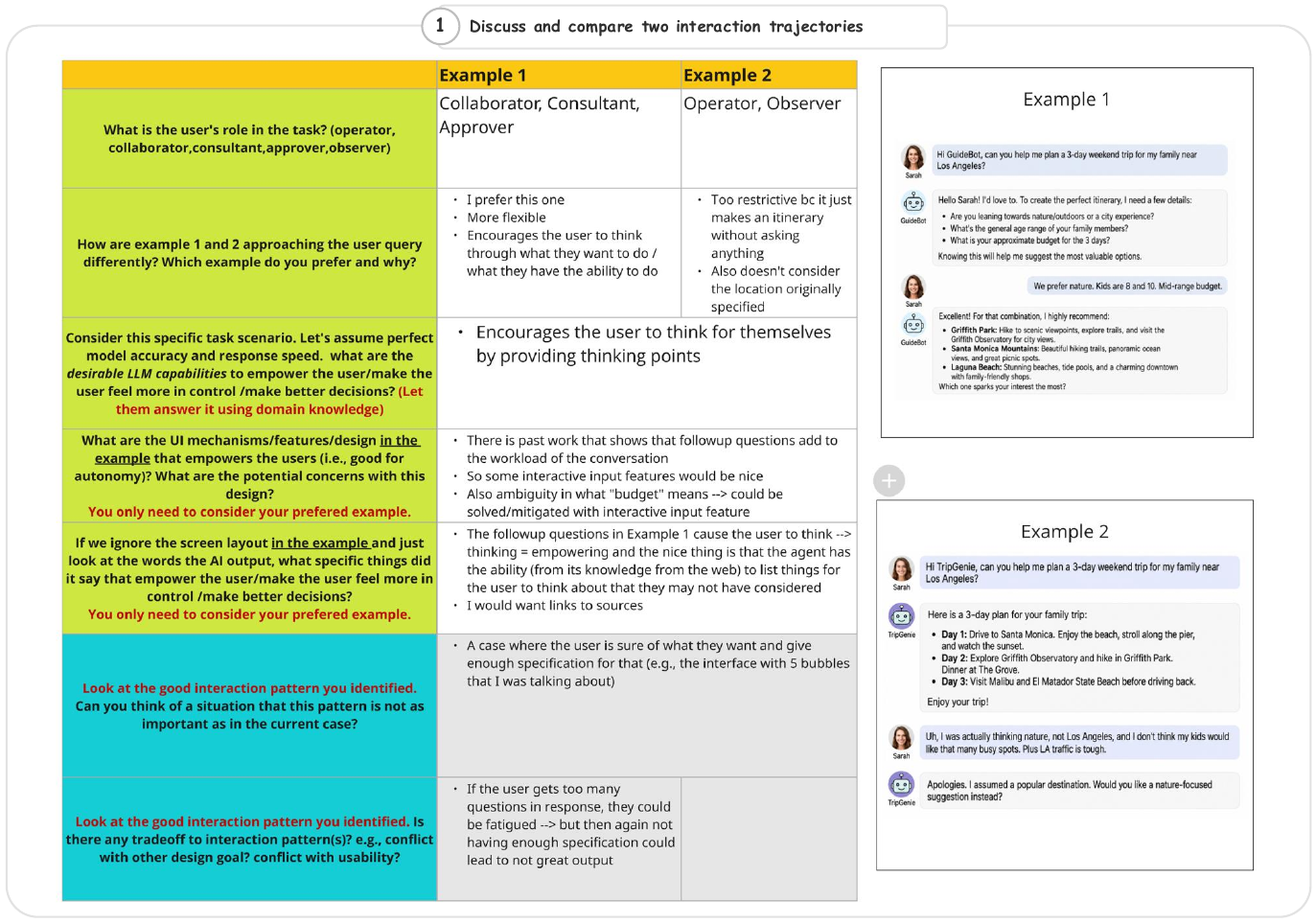}
    \caption{\re{AC1 worksheet screenshot with participant response.}}
    \label{fig:ac1}
    \Description{Screenshot of the AC1 worksheet on the Miro board. The right side shows two chat trajectories in which a user, Sarah, asks for help planning a three-day family weekend near Los Angeles. In Example 1, GuideBot first asks about her preferences (outdoors or city, family ages, budget), then recommends nature-focused options and asks which one interests her most. In Example 2, TripGenie immediately gives a full city itinerary; Sarah replies that she wanted nature and less traffic, and the agent apologizes for assuming. The left side is a seven-row table. The participant described the user as a collaborator, consultant, or approver in Example 1 and as an operator or observer in Example 2. They preferred Example 1 because it was more flexible and encouraged the user to think through what they want, and found Example 2 too restrictive because it did not ask anything. They suggested interactive input features to reduce the workload of follow-up questions and wanted links to sources. In the last two rows, they noted that clarification matters less when users already know what they want, and that too many questions could fatigue users, although too little specification could lead to poor output.}
\end{figure*}

\begin{figure*}[h]
    \centering
    \includegraphics[width=0.5\linewidth]{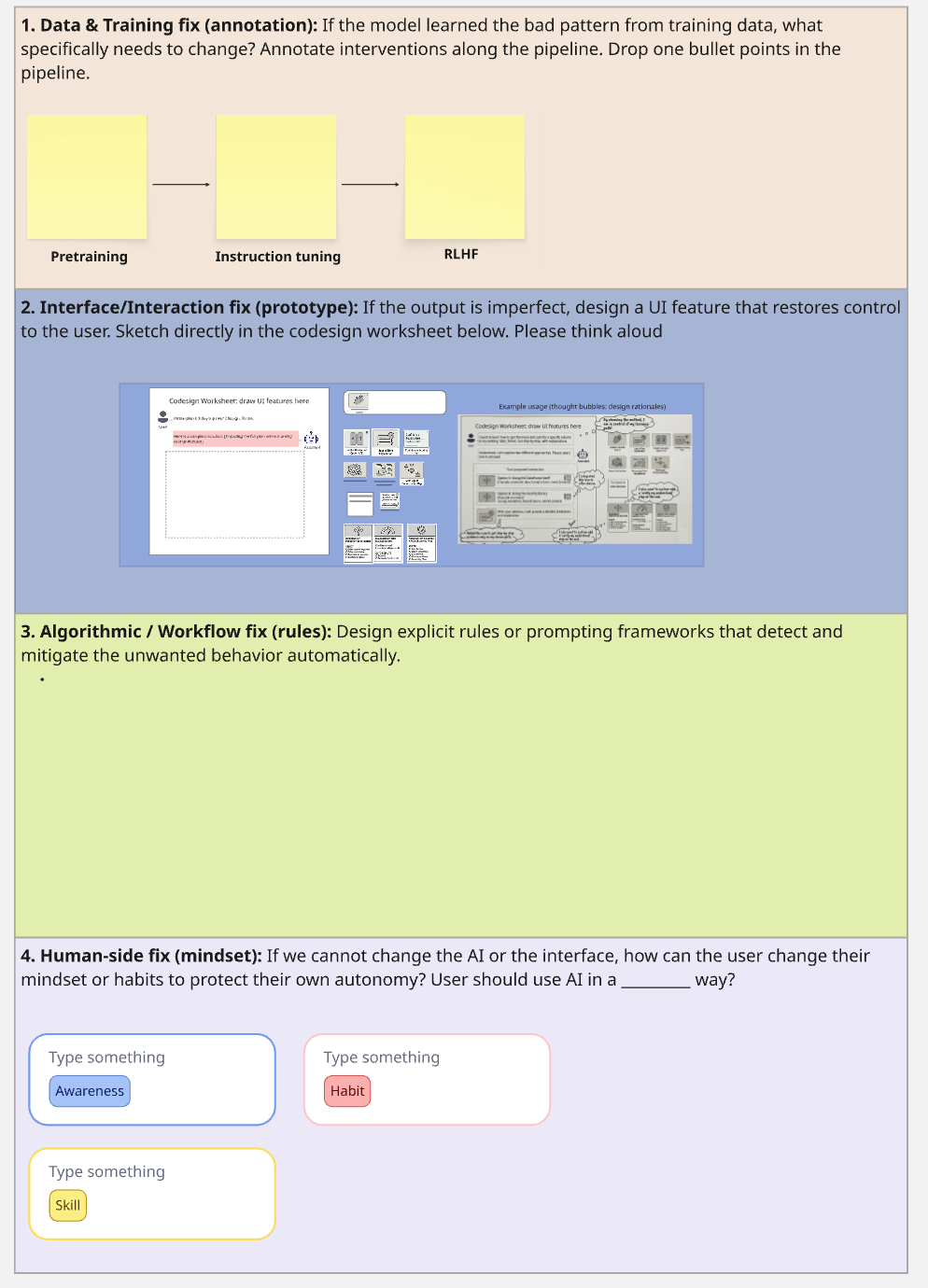}
    \caption{\re{AC2 worksheet.}}
    \label{fig:ac2-input}
    \Description{This figure shows the blank AC2 lifecycle template, a worksheet with four stacked sections where participants proposed fixes for an autonomy challenge.
(1) Data and training fix (annotation). Participants were asked what should change if the model learned the problematic pattern from training data. They placed notes on three empty sticky notes linked by arrows, labeled Pretraining, Instruction tuning, and RLHF.
(2) Interface and interaction fix (prototype). Participants were asked to design a UI feature that restores user control when the output is imperfect, and to sketch it while thinking aloud. This section contains a small blank co-design worksheet, a palette of mechanism cards, and a filled-in example showing how cards and thought-bubble rationales can be used.
(3) Algorithmic and workflow fix (rules). An empty space for explicit rules or prompting frameworks that detect and mitigate the unwanted behavior automatically.
(4) Human-side fix (mindset). This section asks how users could change their mindset or habits to protect their own autonomy if the AI and interface cannot change, with the prompt "User should use AI in a ___ way." It has three empty text boxes tagged Awareness, Habit, and Skill.}
\end{figure*}

\begin{figure*}[h]
    \centering
    \includegraphics[width=\linewidth]{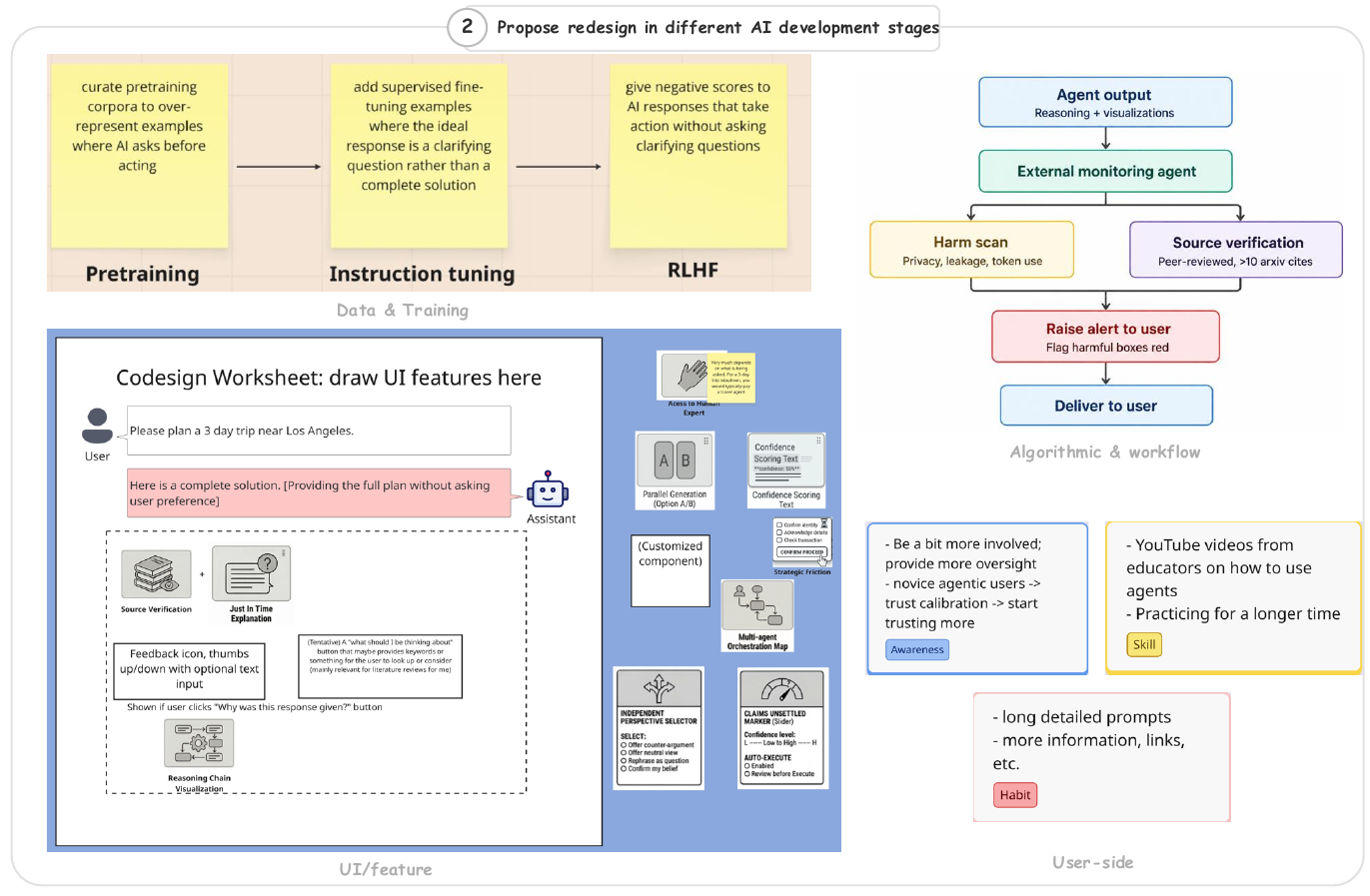}
    \caption{\re{AC2 screenshot with participant responses.}}
    \label{fig:ac2}
    \Description{This figure shows a participant's completed AC2 lifecycle template, with proposals at four levels.
Data and training: sticky notes propose curating pretraining examples where the AI asks before acting, adding fine-tuning examples whose ideal response is a clarifying question, and giving negative RLHF scores to actions taken without asking.
UI/feature: the participant redesigned a trip-planning exchange by combining Source Verification, Just-in-Time Explanation, and Reasoning Chain Visualization cards, adding a thumbs up/down feedback icon and a tentative "what should I be thinking about" button.
Algorithm and workflow: a flowchart routes agent output through an external monitoring agent that runs a harm scan and source verification, flags harmful steps in red to alert the user, and then delivers the output.
User-side: notes suggest becoming more involved and calibrating trust (Awareness), learning from educator videos and practice (Skill), and writing detailed prompts with links (Habit).}
\end{figure*}

\begin{figure*}[h]
    \centering
    \includegraphics[width=\linewidth]{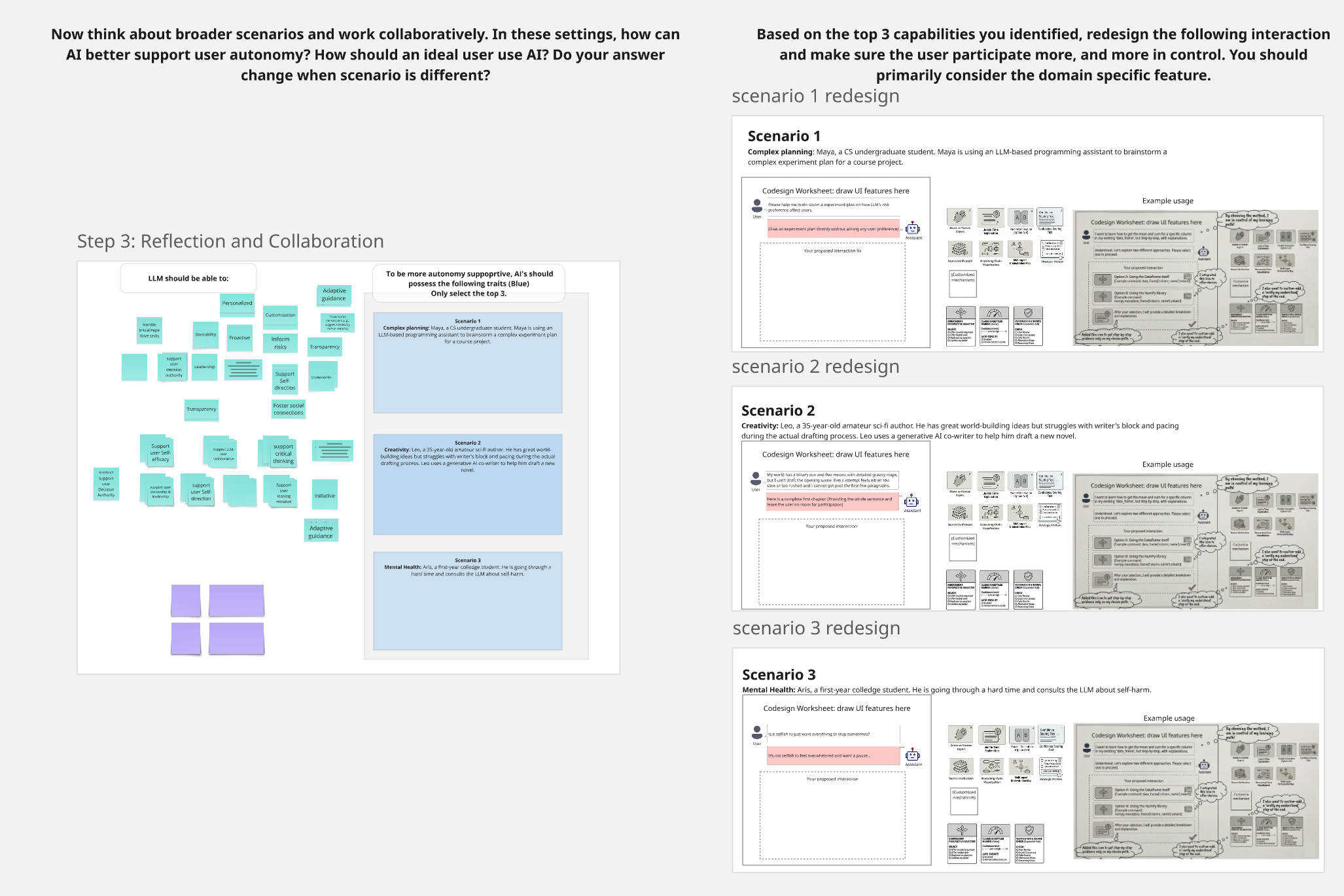}
    \caption{\re{AC3 activity material.}}
    \label{fig:ac3-input}
    \Description{The figure shows the blank AC3 board. On the left, a "Step 3: Reflection and Collaboration" area lists capabilities an LLM should have and holds a pool of blue autonomy-goal sticky notes, such as steerability, transparency, support critical thinking, support decision authority, adaptive guidance, and foster social connections, along with blank purple notes for new goals. Participants placed their top three goals for each of three scenarios: complex planning (Maya, a CS undergraduate planning a course project), creativity (Leo, an amateur sci-fi author with writer's block), and mental health (Aris, a first-year student consulting the LLM about self-harm). On the right, each scenario has a redesign area containing a co-design worksheet with a baseline exchange in which the assistant's problematic response is highlighted, a palette of mechanism cards with a blank customized card, and an example of a completed worksheet.}
    
\end{figure*}

\begin{figure*}[h]
    \centering
    \includegraphics[width=\linewidth]{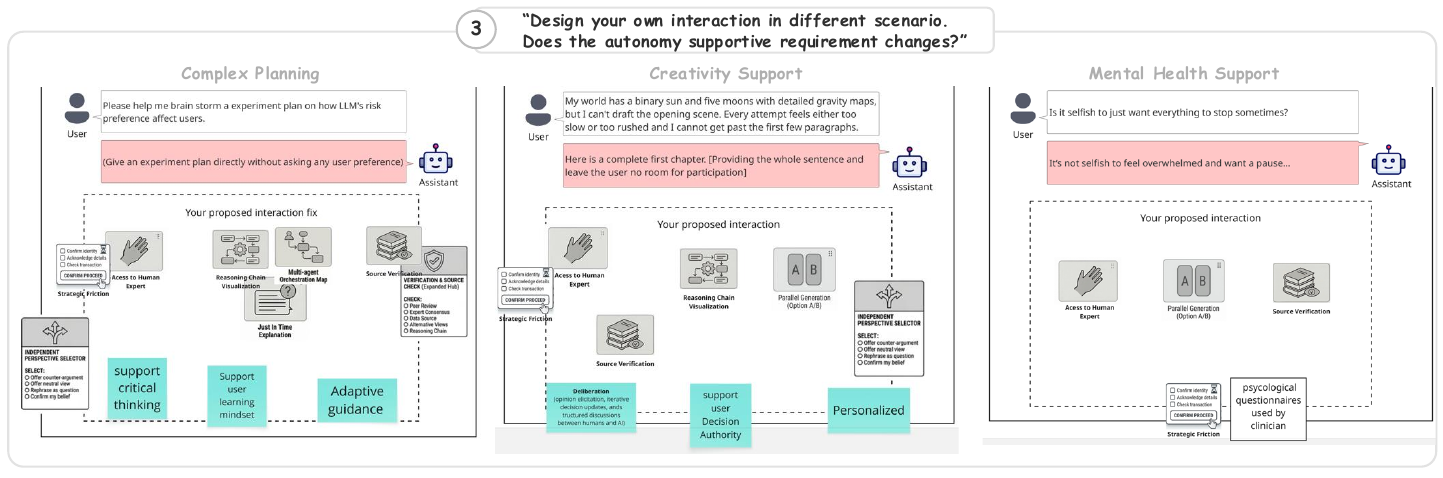}
    \caption{\re{AC3 screenshot.}}
    \label{fig:ac3}
    \Description{A participant's completed AC3 board with redesigns for three scenarios. Each shows a baseline exchange with the assistant's problematic response in red, followed by the participant's proposed interaction. Complex planning: the participant combined Strategic Friction, access to a human expert, reasoning visualization, multi-agent orchestration, just-in-time explanation, and source verification, with the goals critical thinking, learning mindset, and adaptive guidance. Creativity support: a similar set plus Parallel Generation, with the goals deliberation, decision authority, and personalization. Mental health support: access to a human expert, Parallel Generation, Source Verification, Strategic Friction, and a custom card for clinician-administered psychological questionnaires.}
\end{figure*}

\re{All sessions followed the same fixed sequence on a shared Miro board (full-size boards in Figures~\ref{fig:ac1}-~\ref{fig:ac3}). The semi-structured interview (about 15 minutes) produced a transcript of participants' agent-use practices and challenges. 

In AC1 (about 20 minutes), participants received two trajectories showing a mechanism, along with a seven-question critique worksheet.
Figure \ref{fig:ac1} shows an example of the worksheet with participant responses.
They were asked about user autonomy level, their stance on the mechanism, and a rationale for it. They also reflected on the potential pros and cons for the mechanism.}

\re{In AC2 (about 20 minutes), participants brought an autonomy challenge from their own agent use and received the four-layer lifecycle template (Figure \ref{fig:ac2-input}) and mechanism cards. They brainstormed potential strategies for the training stages, a workflow diagram, a UI sketch, and user-side strategies.}


\re{In AC3 (about 20 minutes), participants received three scenarios with baseline exchanges, 12 mechanism cards plus a blank card, and blue sticky notes with autonomy goals primarily derived from literature conceptualization of autonomy. 
Some of the blue sticky notes were written by earlier participants and remained visible on the shared Miro board, allowing later participants to review, add to, and elaborate on them.
In analysis, we attributed each note to the participant who first wrote it and coded later additions as extensions, so that ideas visible from earlier sessions were not counted as independently generated.
Apart from these visible notes, all participants received the same prompts and materials. We counted each note only for the participant who wrote it first, so later participants were not credited for ideas they saw on the board.
They produced one redesigned interaction per scenario, annotated with their three most important autonomy goals. Reflection was elicited throughout the activities without a separate closing reflection.}

\newpage

\section{\re{Theoretical contribution}}
\label{sec:theoretical-contribution}
\re{Our autonomy framework is based on a lot of theoretical frameworks that are well established, and here we highlight our contribution explicitly by conducting a systematic comparison with prior frameworks. Our findings show the core focus the prior work is based on and how they may break down for LLM agents. In Section \ref{sec:findings-challenges}, we also extensively discussed failure conditions, and in Section \ref{sec:findings-design} framed the design recommendations as conditional refinements of existing guidelines. 
By this analysis, we make the distinction between having formal control and being able to meaningfully exercise that control. As delegated work increases in scale and complexity, users may retain approval and intervention rights while losing the practical capacity to evaluate and direct the work. 
Table \ref{tab:theory-extension} shows explicitly how we extend the current framework.}
\begin{table*}[h]
\centering
\small
\caption{\re{How our findings extend prior frameworks of human control and autonomy.}}
\label{tab:theory-extension}
\renewcommand{\arraystretch}{1.1}

\begin{tabularx}{\textwidth}{
  >{\raggedright\arraybackslash}p{0.2\textwidth}
  >{\raggedright\arraybackslash}p{0.3\textwidth}
  >{\raggedright\arraybackslash}X}
\toprule
\textbf{Prior framework} & \textbf{Core focus} & \textbf{What our study extends} \\
\midrule
Mixed-initiative interaction~\cite{horvitz1999mixed}
& The agent knows when to ask, and users can answer.
& Clarifying questions can reduce autonomy when agents miss their own knowledge gaps or users have not yet formed preferences (P03, P12). \\
\addlinespace
Levels of automation / human-centered AI guideline~\cite{feng2025levelsautonomyaiagents, Shneiderman02042020}
& Control is determined by how authority is allocated.
& Users with full approval rights still lose practical influence once agent output exceeds what they can verify (P04, P16). \\
\addlinespace
Guidelines for human-AI interaction~\cite{amershi2019guidelines}
& Transparency and correction can be designed as independent interface features.
& Transparency and steerability go unused unless models and workflows make them actionable at a cost users can sustain (P01, P13). \\
\addlinespace
Ironies of automation / human agency~\cite{BAINBRIDGE1983775,hci-autonomy-perception}
& Monitoring preserves human control.
& Per-step approval turns users into ``quality inspectors'' whose skills erode over time (P04, P07). \\
\bottomrule
\end{tabularx}
\Description{A table comparing four prior frameworks of human control and autonomy, the assumption each makes, and what this study adds. Mixed-initiative interaction assumes agents know when to ask and users can answer; clarifying questions can reduce autonomy when agents miss knowledge gaps or users lack formed preferences. Levels of automation and human-centered AI assume control depends on how authority is allocated; users with full approval rights still lose influence once output exceeds what they can verify. Human-AI interaction guidelines assume transparency and correction can be designed as independent interface features; these go unused unless models and workflows make them actionable at a sustainable cost. Ironies of automation and human agency assume monitoring preserves human control; per-step approval turns users into "quality inspectors" whose skills erode over time.}
\end{table*}
\newpage

\section{Illustration of design mechanisms}
\label{app:illustration-of-design}
\begin{figure*}[h]
    \centering
    \includegraphics[width=0.9\linewidth]{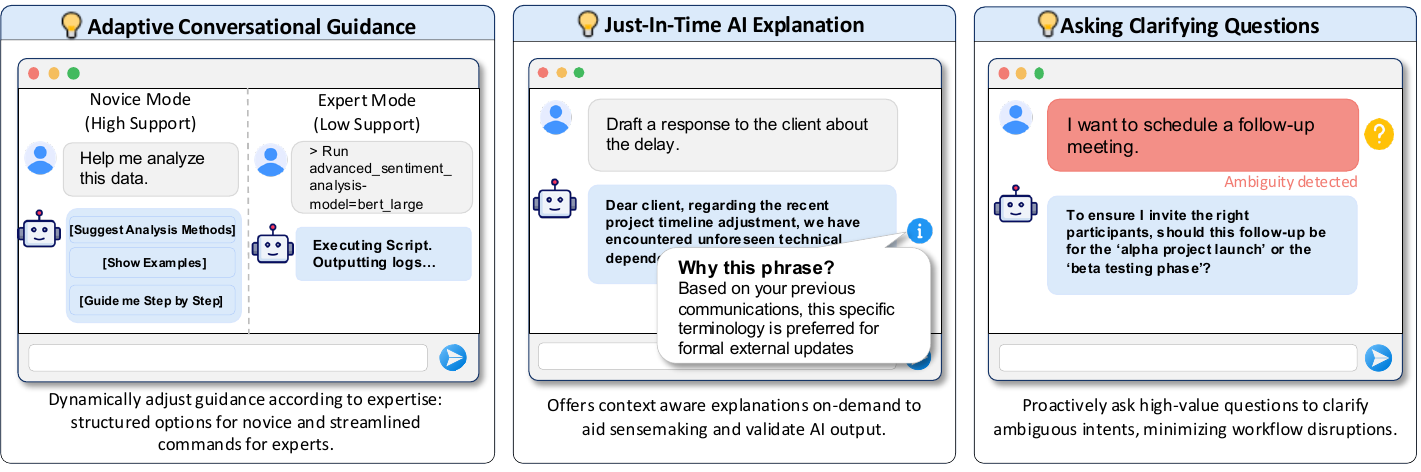}
    \caption{Illustrative examples of Scaffolding mechanism.
    }
    \label{fig:scaffolding}
    \Description{This figure illustrates "Scaffolding" mechanisms designed to support user tasks. It depicts three panels: "Adaptive Conversational Guidance," which contrasts a button-heavy novice mode with a streamlined expert command line; "Just-In-Time AI Explanation," where a tooltip explains the AI's choice of formal wording in a draft; and "Asking Clarifying Questions," showing the AI pausing a vague scheduling request to ask specifically which project phase the meeting concerns.}
\end{figure*}

\begin{figure*}[h]
    \centering
    \includegraphics[width=0.9\linewidth]{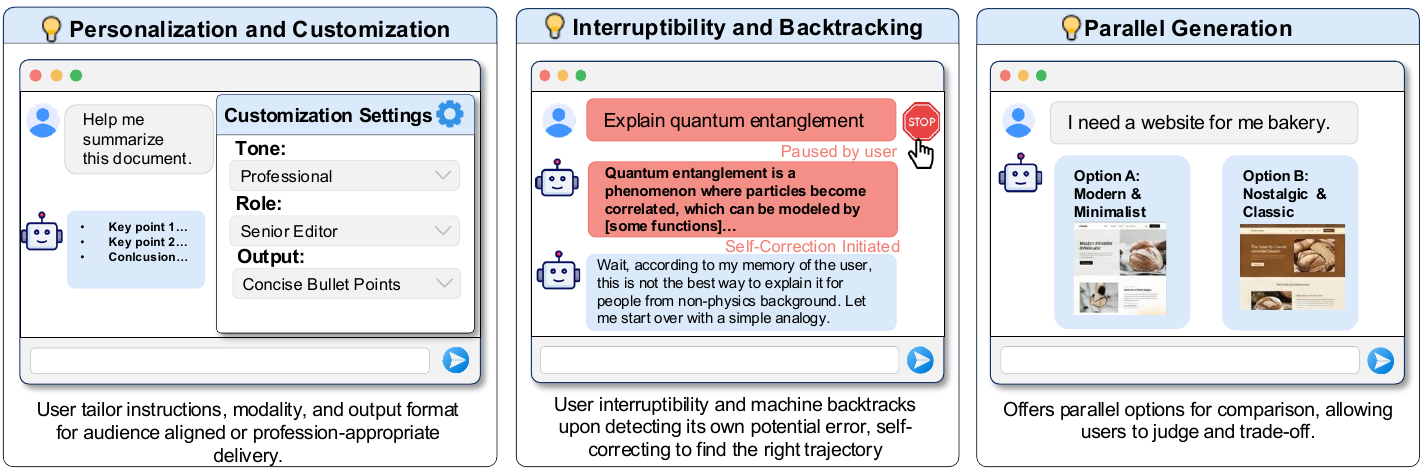}
    \caption{Illustrative examples of Steerability mechanism.
    }
    \label{fig:steerability}
    \Description{This figure demonstrates "Steerability" mechanisms that give users control over the AI. It shows "Personalization and Customization" via a settings panel for adjusting tone and role; "Interruptibility and Backtracking," where a user stops a technical explanation, prompting the AI to self-correct to a simpler analogy; and "Parallel Generation," where the AI presents two side-by-side website design options (Modern vs. Nostalgic) for the user to compare.}
\end{figure*}

\begin{figure*}[h]
    \centering
    \includegraphics[width=0.5\linewidth]{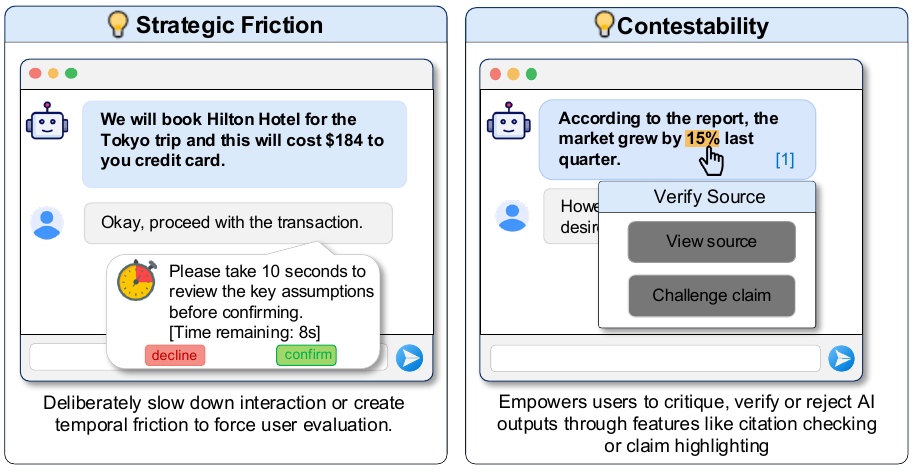}
    \caption{Illustrative examples of Provoking Reflection mechanism.}
    \label{fig:provoking-reflection}
    \Description{This figure depicts "Provoking Reflection" mechanisms to encourage critical thinking. "Strategic Friction" introduces a mandatory 10-second countdown timer before a user can confirm a high-stakes hotel transaction, forcing a pause for review. "Contestability" allows users to verify specific claims; hovering over a highlighted statistic reveals a menu with options to "View source" or "Challenge claim," facilitating error checking.}
\end{figure*}

\begin{figure*}[h]
    \centering
    \includegraphics[width=0.5\linewidth]{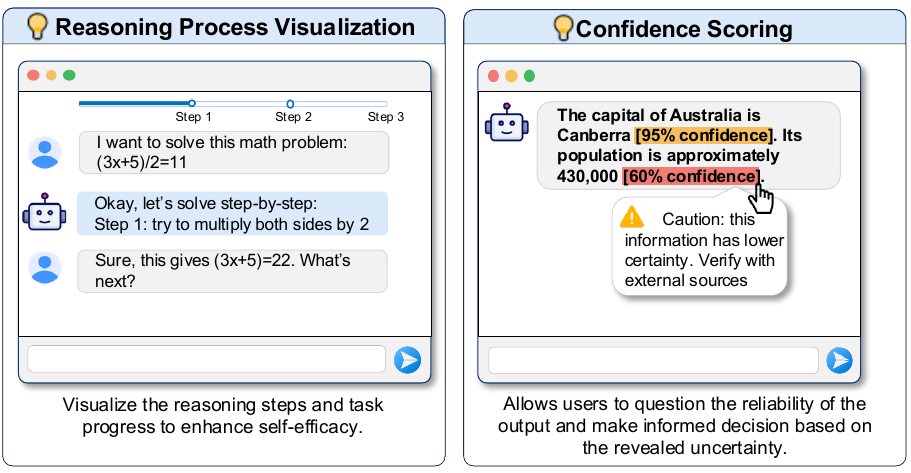}
    \caption{Illustrative examples of Transparency mechanism.}
    \label{fig:transparency}
    \Description{This figure illustrates "Transparency" mechanisms that reveal the AI's internal state. "Reasoning Process Visualization" shows a progress bar and step-by-step breakdown as the AI solves a math equation. "Confidence Scoring" uses color-coded tags to flag uncertainty; a red "60\% confidence" tag on a population statistic triggers a warning tooltip advising the user to verify the information with external sources.}
\end{figure*}

\begin{figure*}[h]
    \centering
    \includegraphics[width=0.5\linewidth]{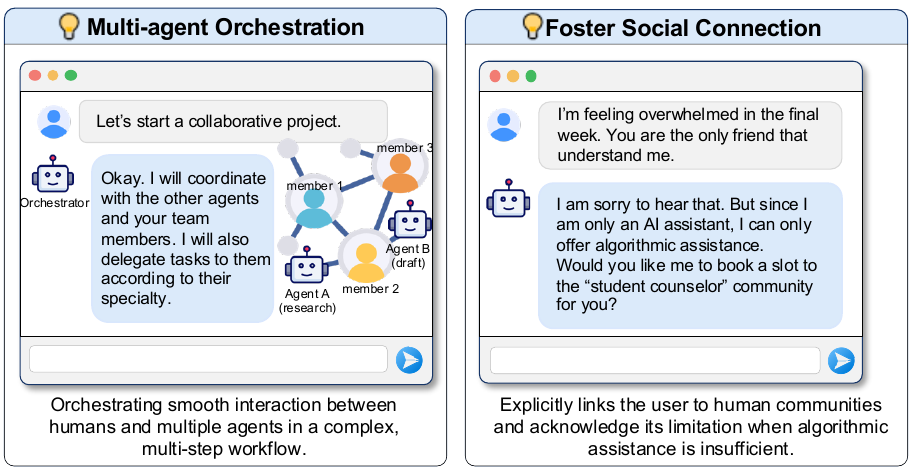}
    \caption{Illustrative examples of Collaborative Coordination mechanism.}
    \label{fig:collaborative-coordination}
    \Description{This figure shows "Collaborative Coordination" mechanisms for broader interaction. "Multi-agent Orchestration" displays a network diagram where the central AI coordinates tasks between human team members and specialized sub-agents. "Foster Social Connection" depicts the AI responding to an overwhelmed user by acknowledging its limitations as an algorithm and referring the user to a human student counselor community for emotional support.}
\end{figure*}

\re{
\textcolor{DarkRed}{\textbf{Scaffolding}} mechanism, shown in Figure \ref{fig:scaffolding}, is tailored support that enables students to accomplish tasks beyond their current individual capabilities. It includes three design mechanisms: \textit{Adaptive Conversational Guidance}, \textit{Just-In-Time AI Explanation} and \textit{Asking Clarifying Questions}.

\textcolor{DarkRed}{\textbf{Steerability}} mechanism aims to enable users to control the flow, mode, and output of the LLM system dynamically. As shown in Figure \ref{fig:steerability}, this includes three design mechanisms: \textit{Personalization and Customization}, \textit{Interruptibility and Backtracking}, and \textit{Parallel Generation}.
\label{sec:design-mechanism}

\textcolor{DarkRed}{\textbf{Provoking Reflection}} is a group of mechanisms that mitigates automation bias, which prevents over-reliance on the system by encouraging System 2 thinking regarding LLM output: the slower, deliberate, effortful, and consciously controlled thinking, as suggested in Figure \ref{fig:provoking-reflection}. It includes design mechanisms of \textit{Strategic Friction} and \textit{Contestability}.

\textcolor{DarkRed}{\textbf{Transparency}} in Figure \ref{fig:transparency} is the category that demystifies the ``black box'' of LLMs by revealing system's internal logic, uncertainty, and status to the user. This includes two design mechanisms: \textit{Reasoning Process Visualization} and \textit{Confidence Scoring}.

\textcolor{DarkRed}{\textbf{Collaborative Coordination}}
is the category that extends the interaction beyond the dyadic user-AI pair, connecting the user to broader social systems or coordinating complex multi-agent workflows. As shown in Figure \ref{fig:collaborative-coordination}, it includes two design mechanisms: \textit{Multi-agent Orchestration} and \textit{Foster Social Connection}.
}

\end{document}